\documentclass[a4paper,fleqn]{cas-sc}

\usepackage{amsmath,amssymb}
\usepackage{booktabs}
\usepackage{tabularx}
\usepackage{longtable}
\newcolumntype{L}[1]{>{\raggedright\arraybackslash\leavevmode}p{#1}}
\newcolumntype{Y}{>{\raggedright\arraybackslash\leavevmode}X}
\newcolumntype{C}[1]{>{\centering\arraybackslash\leavevmode}p{#1}}
\usepackage{needspace}
\usepackage{graphicx}
\usepackage{flafter} %
\usepackage{capt-of}
\usepackage[table]{xcolor}
\usepackage{array}
\usepackage{tikz}
\usetikzlibrary{positioning,arrows.meta,shapes.geometric,fit,calc,backgrounds}
\usepackage[most]{tcolorbox}

\usepackage[authoryear,longnamesfirst]{natbib}
\usepackage{hyperref}
\hypersetup{colorlinks=true,linkcolor=blue,citecolor=blue,urlcolor=blue}

\definecolor{revgreen}{rgb}{0.00,0.00,0.00}
\newcommand{\green}[1]{{\color{revgreen}#1}}

\tcbset{
  gapbox/.style={
    colback=white, colframe=black,
    boxrule=0.5pt, arc=2pt,
    left=1.5em, right=1.5em, top=1.5ex, bottom=1.5ex,
    boxsep=0pt, width=0.82\columnwidth, halign=left,
    before skip=1.5ex, after skip=1.5ex
  }
}

\newcommand{\knowledgegap}[2]{%
\begin{center}
\begin{tcolorbox}[gapbox]
\textbf{G#1}: #2
\end{tcolorbox}
\end{center}
}

\newcommand{\researchpriority}[2]{%
\begin{center}
\begin{tcolorbox}[gapbox]
\textbf{Research Priority #1}: #2
\end{tcolorbox}
\end{center}
}

\makeatletter
\renewcommand\subsubsection{\def\@toclevel{3}%
  \@startsection{subsubsection}{3}{\z@}%
  {-0.5\baselineskip \@plus -2\p@ \@minus -.2\p@}%
  {3.5\p@}%
  {\normalfont\normalsize\bfseries}}
\makeatother


\begin{document}

\title[mode = title]{Do Reference Architectures Deliver? \texorpdfstring{\green{A Practitioner-Informed Research Agenda}}{A Practitioner-Informed Research Agenda}}

\author[usp]{Pouya Ataei}
\ead{pouya.ataei@usp.br}

\author[ruas]{Babak Basharirad}
\ead{b.basharirad@hr.nl}

\author[ovgu]{Daniel Staegemann}
\cormark[1]
\ead{daniel.staegemann@ovgu.de}

\author[usn]{Gerrit Muller}
\ead{gerrit.muller@usn.no} %

\author[usp]{Elisa Yumi Nakagawa}
\ead{elisa@icmc.usp.br}

\affiliation[usp]{organization={University of S\~{a}o Paulo},
                   city={S\~{a}o Carlos},
                   country={Brazil}}

\affiliation[ruas]{organization={Rotterdam University of Applied Sciences},
                   city={Rotterdam},
                   country={Netherlands}}

\affiliation[ovgu]{organization={Otto von Guericke University Magdeburg, Faculty of Computer Science},
                   city={Magdeburg},
                   country={Germany}}

\affiliation[usn]{organization={University of South-Eastern Norway},
                   city={Kongsberg},
                   country={Norway}}

\cortext[1]{Corresponding author}

\shorttitle{Do Reference Architectures Deliver?}
\shortauthors{P.~Ataei et~al.}

\begin{abstract}
\textbf{Context:} Reference architectures (RAs) codify domain knowledge and have guided system design for over three decades.
\textbf{Problem:} Yet evidence on their actual benefits and success conditions remains fragmented, with most RAs in a three-decade mapping classified below the levels of industrial case-study application or use in industry.
\textbf{Objective:} We present an evidence-based, \green{practitioner-informed} research agenda for promoting RA adoption.
\textbf{Method:} We used a sequential mixed-methods design. In Phase~1, we identified empirical evidence in the literature and derived six knowledge gaps (G1--G6) and five priorities (P1--P5) from a 57-publication corpus (\green{1994--2026}). \green{Gap admission is evaluated over the full corpus, with deep thematic coding concentrated on a seven-publication core.} In Phase~2, we reframed them through interviews with nine industry practitioners, using thematic analysis, Likert ratings, and forced ranking.
\textbf{Results:} \green{\hypersetup{linkcolor=revgreen,citecolor=revgreen}Three interpretations emerged from the practitioner accounts: (i) missing measurement instruments may impede assessment of RA benefits; (ii) domain tempo is a candidate influence on perceived gap significance; and (iii) our synthesis of contrasting success-condition accounts motivates codification alongside discovery and empirical testing.}
\textbf{Conclusion:} We contribute a \green{practitioner-informed} research agenda, four conceptual moves to guide adoption decisions, and concrete designs for follow-on empirical studies. On this evidence, RA adoption is best treated as a contextual decision rather than a default best practice.
\end{abstract}


\maketitle

\section{Introduction}
\label{sec:introduction}

The reuse of architectural knowledge has been repeatedly practised across more than three decades, with reference architectures (RAs) as one of the most visible solutions~\citep{angelov2012framework,bass2012software,shaw1996software}. An RA is a generic architecture for a class of systems that captures domain-specific patterns and serves as a foundation for designing concrete architectures within that class~\citep{cloutier2010concept,muller2008reference}. By codifying proven design decisions once and making them reusable, RAs are intended to spare each new project the cost of independently rediscovering the same (or nearly) solutions~\citep{avgeriou2003architectural}. They have also  accordingly become an instrument for knowledge transfer, standardisation, and governance in software projects. 

This set of ``promises'' has driven the adoption of RAs across a wide spectrum of domains, from big data~\citep{ataei2025terramycelium} and MLOps~\citep{kumara2022requirements} to Industry~4.0~\citep{nakagawa2021industry40}, together with  research outputs on how RAs should be designed, classified, and evaluated~\citep{nakagawa2023book}. A broad set of benefits is attributed to them in the literature, including accelerated design, improved quality, a common architectural vocabulary, and reduced onboarding cost~\citep{martinez2017reference,cloutier2010concept,muller2008reference}. \green{These benefits, however, are typically argued from the structure of the RAs rather than demonstrated through measured outcomes. The questions that matter most to an adopting organisation therefore remain unsettled~\citep{angelov2014survey}: when an RA is warranted, and what concrete return to expect.}

The difficulty is that, despite that history, empirical validation of RA benefits is sparse and the available evidence is fragmented. \green{A systematic mapping study spanning three decades classified only 21.6\% of documented RAs in the two highest maturity levels, meaning application in industrial case studies or use in industry~\citep{garces2021three}.} \green{The foundational benefit-realisation evidence dates from 2014 and 2017~\citep{angelov2014survey,martinez2017reference}. Existing work also tends to concentrate on design methodologies~\citep{nakagawa2014consolidating} or on isolated domain-specific RAs~\citep{paakkonen2015reference,kumara2022requirements}, rather than on the conditions under which adoption actually pays off.} The practical consequence is that practitioners and companies deciding whether to adopt an RA have no consolidated, evidence-based account of which benefits to expect, or of the contexts in which they materialise. This is the real-world problem that motivated the conduct of this work.

\green{Our goal is therefore twofold. First, to establish which claimed benefits of RAs are actually backed by evidence and which are not. Second, to use the gaps we found to build a research agenda, then check it against the experience of industry practitioners.} As a result, the main contribution of this paper is to present a research agenda resulting from the literature and industrial practitioners' experience that can promote the successful adoption of RAs. \green{Because several of the individual observations behind that agenda are not new, we state precisely what we do and do not claim as novel.}

\green{\emph{Not novel:} that the empirical evidence for RA benefits is thin, and that a sought-versus-achieved benefit shortfall exists. Both are established, the former in prior work~\citep{garces2021three,galster2011empirically} and the latter by \citet{angelov2014survey}. Several of our six gaps restate concerns earlier reviews have already voiced, and we cite those reviews at each gap rather than presenting the gaps as discoveries. Nor do we claim novelty for the act of publishing a list of research directions, which \citet{nakagawa2023ch9} already provides.}

\green{\emph{Novel:} three things. First, the gap set is \emph{induced} rather than asserted. Existing agendas, including \citet{nakagawa2023ch9}, rest on expert and community judgement; our stated admission rules make our derivation explicit for scrutiny. Second, the priorities are \emph{re-weighted by practitioners before publication} rather than evaluated after the fact: our participants rated and force-ranked the directions as interview probes, which changed the recommended research method for three of them. Studies such as \citet{cavalcante2025relevance} assess architecture research after it has appeared; we let practitioners act on the agenda while it was still revisable. Third, the object of study differs: \citet{nakagawa2023ch9} and the RA-engineering literature ask how RAs should be built, whereas we ask whether the evidence base supports adopting one at all.} \green{Therefore, \emph{our contribution is the combination}: an explicit derivation joined to pre-publication practitioner re-weighting on the adoption question, rather than any single gap or direction within it.}

For this, we structure the study around four research questions (RQs): 
(RQ1) \textit{What benefits have been attributed to RAs in the literature?}
(RQ2) \textit{What empirical evidence exists regarding these claimed benefits?}
(RQ3) \textit{What factors influence the effectiveness of RAs?} and
(RQ4) \textit{\green{What research agenda follows from the identified gaps and practitioners' assessments of five priorities?}}

We answer these questions through a sequential mixed-methods research design with two connected phases. \green{In Phase~1 we conducted a purposive structured synthesis of a 57-publication corpus spanning 1994--2026. We coded it into three artefacts---a corpus census, a 3-axis taxonomy, and a claim-level synthesis matrix---then applied three admission rules to induce six knowledge gaps (G1--G6). Those gaps and the cross-cutting research-practice challenge resulted in five research priorities (P1--P5).} \green{Deep coding was concentrated on a seven-publication} \emph{\green{coded core}} \green{comprising five publications from the 11-publication foundational subset and two field-canonical Layer~B-extended sources. The wider corpus informed our assessment of independence and non-resolution.} \green{In Phase~2 we confronted that agenda with nine semi-structured interviews with senior industry practitioners. We combined six-phase thematic analysis~\citep{braun2006thematic} with Likert significance ratings and forced-ranking instruments, so the gaps and priorities were evaluated as interview probes rather than left as untested scholarly constructs.}

The practitioners assessed and re-weighted the six gaps, with differing levels of endorsement, and their accounts motivated three methodological reframings. First, practitioners most strongly endorsed the gap on the unproven causal link between RA adoption and system quality. \green{Their accounts suggest missing measurement instruments as a possible barrier, alongside unresolved theoretical questions.} Second, \green{practitioners' assessments suggest domain-change speed as a possible influence.} \green{Third, contrasting accounts of standardisation-success conditions motivate our testable proposal: codify claimed tacit knowledge alongside discovery and empirical testing.} \green{We distil these into four conceptual moves and develop six follow-on study designs (F1--F6).} On this evidence, RA adoption is best treated as a contextual decision rather than a default best practice.

The remainder of this paper is organised as follows. Section~\ref{sec:background} presents the theoretical background and related work. Section~\ref{sec:methodology} describes our sequential mixed-methods research design. %
Section~\ref{sec:results} presents the results. Section~\ref{sec:discussion} discusses the results and the threats to validity as well as the mitigation actions. 
Section~\ref{sec:conclusion} concludes our work with the immediate priorities for the field of RA.

\section{Background and Related Work}
\label{sec:background}

This section presents a brief overview of existing definitions of RAs and their typologies and characterisation. The section also situates our contribution relative to closely related studies.

\subsection{Brief Overview of Reference Architectures}
\label{subsec:definitions}

The term ``reference architecture'' has historically been used with varying meanings~\citep{galster2011empirically}. We adopt the canonical definition of \citet{angelov2012framework}, who characterise an RA as ``a generic architecture for a class of systems that is used as a foundation for the design of concrete architectures from this class.'' \green{That definition foregrounds reuse and separates RAs from three neighbouring concepts: (i) Abstract reference models describe functional decompositions without architectural structure~\citep{bass2012software}; (ii) Architectural patterns are more granular~\citep{avgeriou2003architectural,marquez2023tactics}; and (iii) Product line architectures are bounded to one organisation's product family~\citep{cloutier2010concept}.} \green{Prior reviews draw on definitions across domains to show what RAs have in common~\citep[e.g.,][]{galster2011empirically,nakagawa2023ch2}, i.e., RAs operate at high abstraction, focus on architectural qualities, lack a single-stakeholder focus, promote common standards, and act as communication vehicles.}

RAs are traditionally classified by \textit{origin} and \textit{goal}~\citep{angelov2008towards,angelov2012framework}. \green{By origin, \textit{classical RAs} are derived from analysis of existing proven systems, while \textit{preliminary RAs} are designed speculatively for emerging domains. By goal, \textit{facilitation-oriented RAs} transfer knowledge and guide design, while \textit{standardisation-oriented RAs} impose conformance and governance requirements.} \green{Origin and goal together explain why adoption rates vary across domains such as Big Data~\citep{paakkonen2015reference}, MLOps~\citep{kumara2022requirements} and Industry~4.0~\citep{nakagawa2021industry40}.}

\label{sec:characterisation}
\green{Prior work also proposes \textit{multidimensional characterisations} of what an RA contains.} \green{Drawing on} \citet{cloutier2010concept} \green{and} \citet{nakagawa2011ramodel}\green{, we synthesise three recurring elements for this discussion: domain concepts, high-level architectural components, and interface or interaction specifications. This is our synthesis, not a shared taxonomy named by those sources. Two more recur elsewhere: variability points supporting adaptation~\citep{galster2011handling} and quality-attribute guidance~\citep{kazman2000atam,kruchten1995architectural}.} \green{All five appear at different levels of abstraction, from abstract conceptual models to detailed interface and communication specifications, depending on the target domain's maturity and the RA's goals~\citep{valle2020approaches}.}

\green{Because an RA guides design, it must also reconcile \textit{competing stakeholder concerns}~\citep{cloutier2010concept}. Architects use it as a starting point for concrete design. Developers gain codified patterns and conventions~\citep{avgeriou2003architectural}. Organisations use it for standardisation and governance~\citep{angelov2012framework}. Domain experts supply the knowledge to be codified into the concrete design~\citep{nakagawa2014consolidating}. Aligning all those concerns is the primary non-technical challenge for RA adoption.}

\subsection{Related Work}
\label{subsec:related-work}

\green{Four bodies of work bear on this study: secondary studies characterising the RA literature, empirical studies of RA benefits in industry, work on RA evaluation, and research agendas in software architecture more broadly. For each we state what it establishes and what it leaves open, because the gap we address lies in the combination rather than in any single omission.}

\subsubsection{\green{Secondary studies characterising the field}}
\green{\citet{garces2021three} is the closest to ours in scope. Their systematic mapping study spans three decades and 162 RAs, characterising context, goals, application domains, design approaches, and maturity. Only 35 of those (21.6\%) were classified in the two highest maturity levels, meaning assessment through industrial case studies or use in industry. That mapping is a census of what the field has produced: it derives no prioritised research agenda from the census, tests no finding against practitioners, and closes by calling for further empirical evidence. Narrower secondary studies map particular facets:
\citet{valle2020approaches} evaluate 21 RA-description approaches and find 42\% described at a
high level of abstraction with few adhering to ISO/IEC~42010, and \citet{garces2020aal} assess
24 RAs and reference models in ambient-assisted living. Together, these studies establish \emph{what
exists}; none establishes \emph{whether RA adoption delivers}.}

\subsubsection{\green{The closest research agenda, and how ours differs}}
\green{\citet{nakagawa2023ch9} is the most similar artefact to our Section~\ref{sec:agenda}, closing the volume in which \citet{nakagawa2023ch2} characterise RAs for critical domains. Their directions span dynamism and runtime reconfiguration, variability as a first-class concern, and sustainability \emph{of} and \emph{in} RAs. The remainder cover the systematisation of RA engineering across analysis, synthesis and evaluation, alignment of RA description with ISO/IEC/IEEE~42010, instantiation support, and architectural technical debt. Our agenda overlaps theirs on
sustainability and on evaluation, and we treat their formulation as an input rather than a
rival. }

\green{Three differences between the three studies mentioned above and ours matter. First, \emph{derivation}: their directions are expert-authored from literature synthesis and community experience. Ours are induced from a corpus under three stated admission rules (GR1--GR3, Table~\ref{tab:gap-rules}), so each direction traces to the publications that motivate it. Second, \emph{validation}: their directions carry no practitioner rating. Each of our gaps carries a significance rating and each priority a forced rank, enabling practitioner \emph{re-weighting} and our proposal to study G4 through codification alongside discovery (Section~\ref{subsec:finding-codification}). Third, \emph{object}: their emphasis falls on
\emph{engineering} RAs better, while ours on the evidence base for \emph{adopting} them. Those studies and ours are complementary and, where practitioner evidence contradicts a literature-derived expectation, we
report the contradiction rather than absorbing it.}

\subsubsection{\green{Empirical studies of RA benefits in industry}}
\green{A small number of studies collect primary evidence, and they are the basis for the shortfall
this study starts from. \citet{angelov2014survey} surveyed practitioners on sought versus
achieved benefits and report, for instance, that 61\% sought faster design work while 35\%
achieved it. \citet{martínez2013reference} \green{survey stakeholders in selected RA-adopter projects about perceived benefits and drawbacks of RAs}, and
\citet{martinez2015autosar} survey 51 practitioners in the AUTOSAR domain specifically. These three surveys are the field's strongest benefit evidence, yet all report self-assessed perceptions gathered at a single point in time rather than measured outcomes. The sought-versus-achieved baseline remains the 2014 survey, now over a decade old. Our Phase~2 suggests a possible measurement barrier,
without establishing why the baseline has not been improved upon
(Section~\ref{subsec:finding-measurement}).}

\subsubsection{\green{RA evaluation}}
\green{Evaluation is where the field's methodological gap is most explicit.
\citet{angelov2014atamr} adapt ATAM~\citep{kazman2000atam} for RAs after identifying four reasons ATAM does not transfer directly to RAs. \citet{nakagawa2023ch9} observe that industry uses no formal or systematic evaluation method, and that no settled account exists of which qualities an RA evaluation should address. Our contribution is not a further evaluation method
but an account of reported measurement difficulties that may hinder
validation against realised benefits.}

\subsubsection{\green{Research agendas in software architecture more broadly}}
\green{Agenda-setting is an established genre in software architecture, which makes it a fair test of
our design. \citet{pelliccione2023roadmaps} collect community research roadmaps distilled from
ICSA~2022 working sessions, covering quantum software architecture, architectures for AI
systems, value-based ecosystems, continuous alignment in CI/CD pipelines, the empirical basis
for architecture research~\citep{kazman2023empirical}, and architecture education.
\citet{cavalcante2025relevance} take the complementary route, asking 12 experienced practitioners to assess 96 ECSA papers, who judge the research necessary in principle but criticise its generalisability and its added value over existing tools and practices. }

\green{The methodological contrast is instructive: the roadmap genre derives
directions from expert consensus in workshops, and the relevance study evaluates published
research after the fact. Neither induces candidate directions from a literature corpus and then
has practitioners re-weight those specific directions before publication. Our design supplies exactly that combination, and \citet{cavalcante2025relevance}'s finding is also our motivation, since an agenda assembled without practitioner input risks exactly the limited added value they
document.}

\subsubsection{\green{Position}}
\green{Against this body of work, our contribution is not the observation that RA evidence is thin,
which \citet{garces2021three} and \citet{angelov2014survey} already establish, nor a new list of
research directions, which \citet{nakagawa2023ch9} already provide. The contribution is the combination: a gap set induced from a corpus under stated rules, mapped to priorities, then confronted with practitioners who rated and ranked them. The practitioner accounts motivate three proposed reframings, including measurement infrastructure as a possible barrier alongside theoretical questions.}

\section{Methodology}
\label{sec:methodology}
\label{subsec:rqs}

\begin{figure}[htbp]
\centering
\begin{tikzpicture}[
    node distance=3mm and 5mm, %
    every node/.style={font=\footnotesize},
    phasebox/.style={draw, rounded corners=4pt, inner sep=3mm, dashed, thick},
    phasehdr/.style={font=\small\bfseries},
    steplbl/.style={font=\scriptsize\bfseries, text=black!70},
    inputbox/.style={draw, rounded corners=2pt, minimum height=10mm, text width=95mm, align=center, fill=gray!12},
    procbox/.style={draw, rounded corners=2pt, minimum height=10mm, text width=95mm, align=center, fill=green!12},
    artbox/.style={draw, rounded corners=2pt, minimum height=15mm, text width=27mm, align=center, fill=blue!10, font=\scriptsize},
    outbox/.style={draw, rounded corners=2pt, minimum height=10mm, text width=95mm, align=center, fill=orange!18},
    integrate/.style={draw, rounded corners=2pt, minimum height=11mm, text width=105mm, align=center, fill=yellow!20, thick},
    arrow/.style={-{Latex[length=2.4mm,width=2.4mm]}, thick},
    thinarrow/.style={-{Latex[length=2mm,width=2mm]}, semithick}
]

\node[inputbox] (p1in) {\textbf{Input:} RQ1--RQ3 \;$\vert$\; 57-publication corpus (1994--2026)};
\node[procbox, below=of p1in] (p1s1) {\textbf{Step 1.1 --- Corpus construction:} \green{IC1--IC5 / EC1--EC3; Layers A / B / C}};
\node[draw, rounded corners=2pt, fill=green!12, inner sep=1.5mm, font=\scriptsize\bfseries, below=5mm of p1s1] (s2lbl) {Step 1.2 --- Build three review artefacts}; %
\node[artbox, below=1mm of s2lbl] (art2) {\textbf{Three-axis Taxonomy}\\coded core ($n=7$);\\paradigm / domain / method};
\node[artbox, left=5mm of art2] (art1) {\textbf{Master Index}\\census of all 57 pubs;\\evidence score 1--10};
\node[artbox, right=5mm of art2] (art3) {\textbf{Synthesis Matrix}\\coded core ($n=7$);\\per-theme position codes};
\node[procbox, below=6mm of art2] (p1s3) {\textbf{Step 1.3 --- Gap induction:} apply rules GR1--GR3 (independence, non-resolution, cross-artefact corroboration)};
\node[outbox, below=of p1s3] (p1out) {\textbf{Output:} 6 knowledge gaps (G1--G6) \;$\vert$\; 5 research priorities (P1--P5)};

\draw[arrow] (p1in) -- (p1s1);
\draw[thinarrow] (p1s1.south -| art1.north) -- (art1.north);
\draw[thinarrow] (p1s1.south) -- (s2lbl.north);
\draw[semithick] (s2lbl.south) -- (art2.north);
\draw[thinarrow] (p1s1.south -| art3.north) -- (art3.north);
\draw[thinarrow] (art1.south) -- node[left, font=\scriptsize, pos=0.4] {GR1--GR2} (p1s3.north -| art1.south);
\draw[thinarrow] (art2.south) -- (p1s3.north);
\draw[thinarrow] (art3.south) -- node[right, font=\scriptsize, pos=0.4] {GR3} (p1s3.north -| art3.south);
\draw[arrow] (p1s3) -- (p1out);

\begin{scope}[on background layer]
\node[phasebox, fit=(p1in)(p1s1)(s2lbl)(art1)(art3)(p1s3)(p1out), fill=green!3] (p1fit) {};
\end{scope}
\node[phasehdr, anchor=north west] at ($(p1fit.north west)+(1mm,4mm)$) {Phase~1: Literature-Informed Analysis}; %

\node[integrate, below=6mm of p1fit.south] (integ)
    {\textbf{Integration:} the six gaps (G1--G6) and five priorities (P1--P5) become the Phase~2
     interview instruments --- Likert significance probes, forced-ranking targets, and the deductive seed of the coding frame};
\draw[arrow] (p1out.south) -- (integ.north);

\node[inputbox, below=11mm of integ.south] (p2in) {\textbf{Input:} RQ4 \;$\vert$\; Phase~1 agenda (G1--G6, P1--P5)}; %
\node[procbox, below=of p2in] (p2s1) {\textbf{Step 2.1 --- Interviews:} $N=9$ semi-structured interviews (I1--I9); purposive maximum-variation sampling};
\node[procbox, below=of p2s1] (p2s2) {\textbf{Step 2.2 --- Analysis:} thematic analysis (Braun \& Clarke) with Likert ratings and forced-ranking data};
\node[procbox, below=of p2s2] (p2s3) {\textbf{Step 2.3 --- Meta-inference:} reconcile the literature-derived agenda against practitioner evidence};
\node[outbox, below=of p2s3] (p2out) {\textbf{Output:} \green{practitioner-informed} agenda --- 3 reframings (Rf1--Rf3), 4 contributions (C1--C4), 6 follow-on studies (F1--F6)};

\draw[arrow] (p2in) -- (p2s1);
\draw[arrow] (p2s1) -- (p2s2);
\draw[arrow] (p2s2) -- (p2s3);
\draw[arrow] (p2s3) -- (p2out);

\begin{scope}[on background layer]
\node[phasebox, fit=(p2in)(p2s1)(p2s2)(p2s3)(p2out), fill=blue!3] (p2fit) {};
\end{scope}
\node[phasehdr, anchor=north west] at ($(p2fit.north west)+(1mm,4mm)$) {Phase~2: Practitioner Validation}; %

\draw[arrow] (integ.south) -- (p2in.north);

\end{tikzpicture}
\caption{\green{Sequential two-phase research design. Phase~1 synthesises the literature into six knowledge gaps and five research priorities. Phase~2 assesses the original gaps and priorities; author synthesis yields three reframings, four conceptual contributions and six proposed study designs.}}
\label{fig:research-design}
\end{figure}
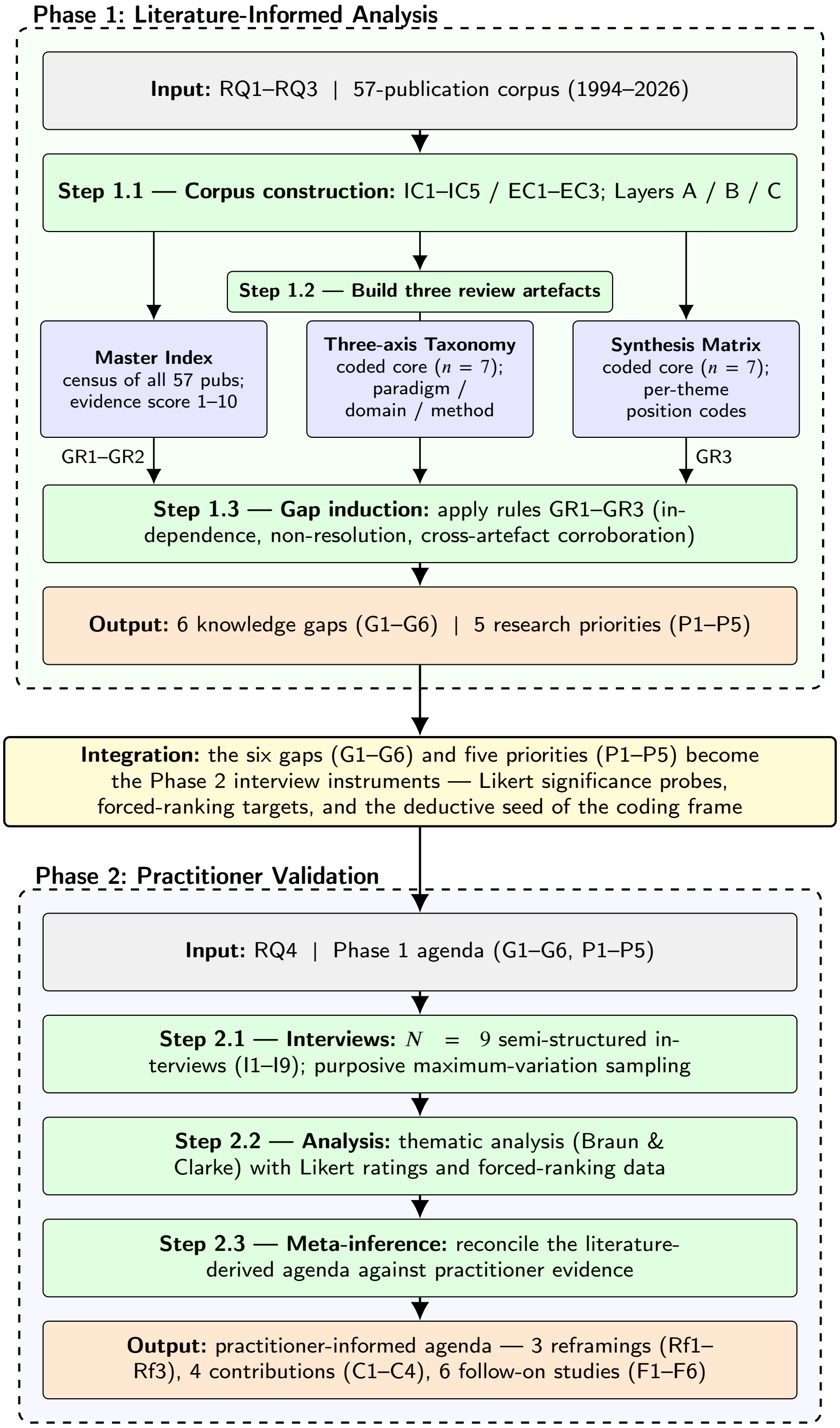

This study employs a sequential mixed-methods design with two connected phases (Figure~\ref{fig:research-design}). \green{Phase~1 induces a research agenda from the literature (Section~\ref{subsec:phase1}). RQ1 (claimed benefits), RQ2 (empirical evidence for them), and RQ3 (factors influencing effectiveness) are answered through a purposive structured synthesis of a 57-publication corpus, described in Steps 1.1 and 1.2 (Sections~\ref{subsubsec:p1-corpus} and~\ref{subsubsec:p1-artefacts-overview}). Applying the gap-induction rules GR1--GR3 to that evidence, in Step 1.3 (Section~\ref{subsubsec:p1-induction}), yields six knowledge gaps G1--G6. These inform priorities P1, P2, P3, and P5; P4 addresses the cross-cutting research-practice gap (Section~\ref{sec:challenges}), completing the five-priority agenda.} %

\green{The phases are instrumentally connected: the gaps and priorities induced in Phase~1 become the interview probes of Phase~2 (Section~\ref{subsec:phase2}).} The codes used throughout this paper (e.g., GR\textit{i}, G\textit{j}, and P\textit{k}) are summarised in Appendix~\ref{subsec:notation} (Table~\ref{tab:notation}). \green{The replication package provides the literature-review artefacts, coded interview summaries, and analysis scripts. Access and confidentiality arrangements are described in Data availability.}

\subsection{Phase 1: Literature-Informed Analysis}
\label{subsec:phase1}

\subsubsection{Step 1.1: Corpus Construction}
\label{subsubsec:p1-design}
\label{subsubsec:p1-criteria}
\label{subsubsec:p1-corpus}

Phase~1 is a \emph{purposive structured review} rather than a fresh systematic literature review (SLR). \green{Rigorous SLRs and mapping studies of RAs already exist, and re-running one over the same primary studies would duplicate prior effort without adding methodological value~\citep{kitchenham2002preliminary}.} \green{We therefore treat those secondary studies as our primary evidence base. The corpus is central and pivotal rather than exhaustive, in the sense of} \citet{cooper1988organizing}: \green{every analytical claim is anchored in at least one source whose contribution is documented, without aiming at statistical exhaustiveness.} The trade-offs of this design are evaluated as threats to validity in Section~\ref{subsec:threats}.

\green{Table~\ref{tab:criteria} presents five inclusion criteria (IC1--IC5) and three exclusion criteria (EC1--EC3), with rationales and operationalisations. The corpus layers (Appendix~\ref{appsub:selection-log}, Figure~\ref{fig:corpus-layers}) are: \emph{Layer~A} ($n=6$), anchor secondary studies jointly digesting more than 3{,}600 screened publications; \emph{Layer~B} ($n=7$), comprising B-strict ($n=5$) and field-canonical B-extended ($n=2$); and \emph{Layer~C} ($n=44$), complementary and recent publications. The B-strict criterion is three Layer~A citations or a primitive used by Layer~A, identified through backward snowballing~\citep{wohlin2014snowballing}. \green{Of the 57 publications, 56 have assigned years spanning 1994--2026 (median 2015.5).} Selection and coding limitations are discussed in Section~\ref{subsec:limitations}.}

\green{Publication identifiers P1--P57 follow the Master Index and Appendix~\ref{app:layer-assignment}; they are distinct from research priorities P1--P5. The census covers all 57 publications, while the taxonomy and synthesis matrix cover a seven-publication \emph{coded core}: P2, P3, P8, P10, P13, P14 and P18. Five belong to the 11-publication foundational subset (Layers A and B-strict); P2 and P14 are field-canonical B-extended sources. GR3 uses the five coded foundational publications.}

\green{Section~\ref{subsubsec:gr3-sensitivity} examines the effects of excluding selected publications and study/case entries.} The complete per-publication layer assignment is given in Appendix \ref{app:layer-assignment}; search strings, the selection funnel, corpus structure (Figure~\ref{fig:corpus-layers}) and pipeline (Figure~\ref{fig:phase1-pipeline}) appear in Appendix \ref{app:methodology-audit}.

\begin{table*}[!ht]
\centering
\caption{Inclusion and exclusion criteria for Phase 1 corpus construction.}
\label{tab:criteria}
\footnotesize
\setlength{\tabcolsep}{4pt}
\begin{tabular}{@{}p{0.05\textwidth}p{0.25\textwidth}p{0.22\textwidth}p{0.28\textwidth}
p{0.14\textwidth}@{}}
\toprule
\textbf{ID} & \textbf{Criterion} & \textbf{Methodological Rationale} & \textbf{Operationalisation / Example} & \textbf{Applied to} \\
\midrule
\multicolumn{5}{l}{\textbf{Inclusion Criteria (Satisfy All)}} \\
\midrule
IC1 & \textbf{Topic:} Explicit RA concept, process, evaluation, adoption, or exemplary domain-specific RA. & Focuses the corpus on publications addressing the RA construct directly. & Abstract or introduction states an RA contribution (concept, design, adoption). & All candidate studies \\
IC2 & \textbf{Venue:} Peer-reviewed journal, conference, book chapter, or foundational SEI tech report. & Ensures a baseline of scholarly peer-review rigour. & Peer-reviewed publications or independently-documented SEI technical reports. & All candidate studies \\
IC3 & \textbf{Period:} Published between 1990 and \green{2026} inclusive. & Captures modern RA literature from architectural styles to current year. & 1990 is lower bound (enabling styles~\citep{shaw1996software}); \green{2026} is corpus closure. & All candidate studies \\
IC4 & \textbf{Language:} Available in English. & Feasibility for line-level qualitative coding. & Publication text must be written in English. & All candidate studies \\
IC5 & \textbf{Accessibility:} Full text accessible. & Permits line-level coding to construct taxonomy and synthesis matrix. & Full text retrievable in PDF or printed format. & All candidate studies \\
\midrule
\multicolumn{5}{l}{\textbf{Exclusion Criteria (Exclude if any are met)}} \\
\midrule
EC1 & \textbf{Insufficient methodological detail:} Editorial, abstract-only, or workshop position paper. & Eliminates short papers lacking methodological or empirical detail. & 1--2 page workshop summaries or introductory editorials. & Candidate studies passing IC1--IC5 \\
EC2 & \textbf{Generic architecture:} Generic design/tactics without RA constructs. & Avoids conflation of RAs with general software design patterns or styles. & Study on microservices or tactics without explicit RA connection. & Candidate studies passing IC1--IC5 \\
EC3 & \textbf{Superseded:} Superseded by a later, more comprehensive version in the corpus. & Avoids double-counting the same underlying study's contributions. & Conference paper whose extended journal version is included.$^{\dagger}$ & Candidate studies passing IC1--IC5 \\
\bottomrule
\end{tabular}

\medskip
\noindent\footnotesize $^{\dagger}$\green{\hypersetup{linkcolor=revgreen,citecolor=revgreen}Three publication pairs are retained as explicit exceptions to EC3 to preserve distinct evolutionary stages: publications P2 and P3~\citep{angelov2012framework,angelov2008towards}; the ATAM precursor~\citep{kazman1994saam} and technical report~\citep{kazman2000atam}; and publications P40 and P29. P40 and P29 share gray-literature findings, while P29 adds expert validation and requirement refinement. Their overlapping findings are not treated as independent corroboration.} \green{\hypersetup{linkcolor=revgreen,citecolor=revgreen}For publication P44, the 2013 conference publication was retained as the indexed corpus entry, while its 2017 journal extension supplied additional empirical detail~\citep{martínez2013reference,martinez2017reference}. Findings from the extension are cited to the 2017 publication; the two versions were not counted as separate corpus entries.}
\end{table*}
\subsubsection{Step 1.2: Build Three Review Artefacts}
\label{subsubsec:p1-artefacts-overview}
\label{subsubsec:p1-procedure}
\label{subsubsec:p1-taxonomy}
\label{subsubsec:p1-synthesis}

The corpus was coded into three artefacts, summarised in Table~\ref{tab:artefact-overview}, following the staged census, classification, and synthesis pattern recommended for software-engineering secondary studies~\citep{petersen2015guidelines}. \green{We kept them separate because a single extraction sheet would conflate three distinct questions: what is in the corpus, how it is partitioned, and what claims it makes. That is the conflation} \citep{webster2002analyzing} \green{that warns against when they argue author-centric summaries fail to synthesise a literature. Three artefacts keep the census, classification and claim-synthesis questions concept-centric and apart.}

\paragraph{Artefact 1: Master Index.} \green{It is a census record for each of the 57 publications, with a brief core-contribution statement and an \emph{evidence score} on a 1--10 scale.} \green{The rubric (Table~\ref{tab:evidence-rubric}) was fixed before scoring began. It distinguishes empirical from conceptual contributions, following established guidance on assessing empirical rigour~\citep{kitchenham2002preliminary}, and scores the rigour of the support a publication itself provides, not its citation impact.} \green{The evidence score is ordinal, combining study type and evaluation scope. It serves as the threshold for GR2 (Table~\ref{tab:gap-rules}), rather than as a continuous measure of evidence strength.} \green{The observed scores range from 4 to 8; no publication was assigned to the highest band (9--10). Section~\ref{subsec:phase1-results} reports the distribution.}

\paragraph{Artefact 2: Three-axis taxonomy.} \green{The coded core (Section~\ref{subsubsec:p1-corpus}) was} cross-classified along three descriptive axes: \emph{architectural paradigm}, \emph{application domain}, and \emph{research methodology}. \green{The axis design follows the faceted-classification guidance of} \citet{petersen2015guidelines} \green{and specialises the purpose, context, and design dimensions of Angelov et al.'s RA classification framework~\citep{angelov2012framework,angelov2014survey}.} \green{The axes are descriptive rather than orthogonal: a publication may occupy several bins on an axis, or none where it commits to no single value.} The full per-bin populations, including bins registered at axis-design time \green{with no recorded assignments in the coded core}, are reported in Appendix \ref{appsub:taxonomy-bins}.

\paragraph{Artefact 3: Synthesis matrix.} It refers to a paper-by-theme grid over the \green{coded core, comprising five foundational publications} together with the two field-canonical Layer~B-extended sources, \green{whose retained entries include definitional and study- or case-based material}. \green{It follows the concept-centric matrix of} \citet{webster2002analyzing} \green{as proceduralised for software engineering by} \citet{cruzes2011recommended}. \green{Themes were generated by constant comparison~\citep{seaman1999qualitative} under a hybrid deductive/inductive protocol, starting from a deductive seed of seven themes and terminating at theoretical saturation with 23 registered themes~\citep{guest2006saturation,braun2006thematic}.}

\green{Each populated cell carries one of four position codes: \emph{Foundational} for definitions, or \emph{Supports}, \emph{Nuances} and \emph{Contradicts} for the source's position on a theme. Support may be conceptual or empirical, as indicated by the cell's evidence description. The complete theme index and position-code distribution are reported in Appendix \ref{appsub:themes}.}

\begin{table}[htbp]
\centering
\caption{The three analysis artefacts at a glance. \green{The Master Index covers the whole corpus; the taxonomy and synthesis matrix are coded on the seven-publication coded core defined in Section~\ref{subsubsec:p1-corpus}.}}
\label{tab:artefact-overview}
\footnotesize
\begin{tabular}{@{}p{0.05cm}p{1.5cm}p{5.6cm}p{4.5cm}p{3.0cm}@{}}
\toprule
\textbf{\#} & \textbf{Artefact} & \textbf{Question it answers} & \textbf{Coverage} & \textbf{Coding depth} \\
\midrule
1 & Master Index & What is in the corpus, and how strong is its evidence base? & All 57 publications & %
Census: contribution statement + 1--10 evidence score
\\[2pt]
2 & Three-axis taxonomy & How is the corpus partitioned structurally (paradigm, domain, methodology)? & Coded core: \green{5 foundational + 2 B-extended} & Classification: tag per axis \\[2pt]
3 & Synthesis matrix & What positions does the corpus take on each theme? & Coded core: \green{5 foundational + 2 B-extended} & Synthesis: position code per theme \\
\bottomrule
\end{tabular}
\end{table}
\begin{table}[!ht]
\centering
\caption{Evidence-score rubric applied to the 57-publication corpus (Master Index). Each two-point band distinguishes preliminary/limited scope (lower score) from rigorous/expanded evaluation (higher score) as detailed in Section~\ref{subsubsec:p1-procedure}.}
\label{tab:evidence-rubric}
\footnotesize
\begin{tabular}{@{}p{0.6cm}p{15.4cm}@{}}
\toprule
\textbf{Band} & \textbf{Description} \\
\midrule
9--10 & \textbf{\green{Empirical (high):}} Empirical validation through large-scale industry case studies or controlled experiments. \\
7--8  & \textbf{\green{Empirical/secondary (solid):}} Solid methodology (SLR/SMS, multi-case study) with replicable results and clear protocol. \\
5--6  & \textbf{\green{Conceptual (limited validation):}} Conceptual contribution (framework, method, model) with limited empirical validation. \\
3--4  & \textbf{\green{Position/experience report:}} Position paper or experience report with anecdotal evidence only. \\
1--2  & \textbf{\green{Tangential/incomplete:}} Tangentially relevant or methodologically incomplete. \\
\bottomrule
\end{tabular}
\end{table}
\subsubsection{Step 1.3: Gap Induction}
\label{subsubsec:p1-induction}

A knowledge gap is a claim of unmet need that survives all three admission rules in Table~\ref{tab:gap-rules}: independence (GR1), non-resolution (GR2), and cross-artefact corroboration (GR3). \green{GR1 and GR2 are evaluated over the full 57-publication corpus through the Master Index. GR3 draws on the five foundational publications within the seven-publication coded core (Section~\ref{subsubsec:p1-corpus}).} \green{That core consists of consolidating secondary studies and primitive-defining sources. GR3 therefore supplies convergent structural visibility rather than independent confirmation, meaning the same gap surfaces both as an under-populated taxonomy bin and as a thinly evidenced theme. The evidential weight of each admitted gap rests on GR1 and GR2.}

\green{\vspace{.2cm}\noindent\textbf{\green{Sensitivity to corpus and coding scope.}}}
\label{subsubsec:gr3-sensitivity}
\green{Supplementary sensitivity analyses examine how excluding selected publications and background-source entries changes corpus membership and coded coverage. The replication package provides the full results, scripts, and inputs.} The application of these rules is reported in Section~\ref{subsec:phase1-results}, and \green{Table~\ref{tab:gap-priority-trace} summarises each gap, its related themes, and its resulting priority.}

\begin{table*}[htbp]
\centering
\caption{Gap-induction rules for admitting literature-derived gaps (Phase 1).}
\label{tab:gap-rules}
\footnotesize
\setlength{\tabcolsep}{4pt}
\begin{tabular}{@{}p{0.04\textwidth}p{0.23\textwidth}p{0.32\textwidth}p{0.27\textwidth}p{0.07\textwidth}@{}}
\toprule
\textbf{ID} & \textbf{Admission Rule} & \textbf{Methodological Rationale} & \textbf{Operationalisation / Example} & \textbf{Applied in} \\
\midrule
GR1 & \textbf{Independence:} Identified as an open question by $\ge 2$ independent author teams, or $\ge 1$ Layer-A secondary study. & Prevents idiosyncratic findings by ensuring consensus across distinct, non-overlapping research groups. & Gap identified by non-overlapping author teams, or by \citet{garces2021three} (Layer~A). & Sections \ref{sec:evidence} and \ref{sec:factors} \\
GR2 & \textbf{Non-resolution:} No recent, high-evidence study in the corpus resolves the gap. & Focuses the agenda on unresolved issues, ignoring gaps already addressed in recent years. & No publication with evidence score $\ge 7$ and publication year $\ge 2018$ addresses and resolves the gap. \green{The $\ge 7$ cut is a study-type boundary, so \green{we enumerate known and possible GR2 numerical candidates across thresholds} (Section~\ref{subsubsec:gr2-sensitivity}).} & Sections \ref{sec:evidence} and \ref{sec:factors} \\
GR3 & \textbf{Corroboration:} Gap is independently visible in at least two of the three analysis artefacts. & Requires the gap to surface from more than one analytical angle (structural taxonomy bin \emph{and} thematic position-coding), giving convergent visibility rather than independent confirmation. & Gap appears as under-populated taxonomy bin \emph{and} theme with low empirical (non-conceptual) support. & Sections \ref{sec:evidence} and \ref{sec:factors} \\
\bottomrule
\end{tabular}
\end{table*}

\green{\vspace{.2cm}\noindent\textbf{Sensitivity of GR2 to the evidence-score threshold.}}
\label{subsubsec:gr2-sensitivity} \green{We examined sensitivity to the evidence-score threshold by lowering it from 7 to 5 while retaining the 2018 recency boundary. This widens the set of publications considered as potential evidence that a gap has been resolved.} 
\green{Lowering the threshold increases the numerically eligible set from 11 publications to 21--22, depending on one undated entry. The exclusion scenarios and source-level assessment requirements are documented in the replication package.}

\green{\vspace{.2cm}\noindent\textbf{Coding reliability.}}
\label{subsubsec:p1-coding}
Coding for all three artefacts was performed by the lead author. \green{The evidence-score rubric was fixed before scoring, and theme-position codes were checked against their sources on a second pass. The selection criteria, rubric, and gap-induction rules make the analytical approach explicit. Single-coder interpretation remains a limitation (Section~\ref{subsec:threats}).}

\subsection{Phase 2: Practitioner Validation}
\label{subsec:phase2}
\label{subsubsec:p2-objective}

\green{Phase~2 assesses the six gap (G1--G6) and five priorities (P1--P5) through practitioner judgement. Here, \emph{validation} means assessing gap significance and priority relevance. This follows the expert-panel methodology of} \citet{beecham2005expert} \green{and practitioner relevance assessments of} \citet{lo2015practitioners}\green{, replicated by} \citet{franch2022practitioners} \green{and} \citet{cavalcante2025relevance} \green{in other software-engineering sub-fields.}

\subsubsection{Step 2.1: Interviews}
\label{subsubsec:p2-collection}

We recruited nine expert practitioners (I1--I9) through purposive maximum-variation sampling~\citep{patton2002qualitative}, seeking breadth across application domain and organisation size (Table~\ref{tab:demographics}); experience ranges up to 39 years with a median of 15. \green{The realised sample ($N=9$) is smaller than the planned 12--18. New-code yield became low at interview~7, although one further sub-code appeared at I9 (Figure~\ref{fig:saturation})~\citep{guest2006saturation,hove2005experiences}. The participants span seven domain families and two organisation-size bands. Following practitioner-relevance studies~\citep{lo2015practitioners,franch2022practitioners,cavalcante2025relevance}, we use their assessments as exploratory priority signals. A larger sample is needed to assess the generalisability of our study.}

\begin{table*}[!htbp]
\caption{Participant demographics. I1--I9 are industry practitioners. All identifying information has been replaced by ID codes to protect participant anonymity. \green{Organisation-size bands describe reported current or recent organisational experience, not a uniform current-employer snapshot. \textsuperscript{a}\,Size refers to the parent organisation except for this participant, who reported the size of his business unit.}}
\label{tab:demographics}
\footnotesize
\begin{tabular*}{\textwidth}{@{\extracolsep{\fill}}lp{0.35\textwidth}cp{0.30\textwidth}@{}}
\toprule
\textbf{ID} & 
\textbf{Domain} & \textbf{Experience (years)} & \textbf{Organisation Size (employees)} \\
\midrule
I1 & %
Payments / fintech          & 6    & 500--5000       \\
I2 & %
Middleware / integration    & 28   & 500--5000       \\
I3 & %
Airline / aviation          & 8    & $>$5000          \\
I4 & %
Fintech / sustainability    & 15   & 500--5000       \\
I5 & %
Enterprise software (automotive) & 12 & 500--5000       \\
I6 & %
SaaS platforms              & 14   & 500--5000       \\
I7 & %
Cloud infrastructure (SaaS) & 20   & $>$5000\green{\textsuperscript{a}}          \\
I8 & %
Web / back-end systems      & 17   & $>$5000          \\
I9 & %
Smart industry / logistics  & 39   & $>$5000          \\
\bottomrule
\end{tabular*}
\end{table*}

Data were collected through semi-structured interviews \green{of between roughly 20 and 80 minutes (median 50), conducted via video call.} \green{This form suits research needing both structured data and rich qualitative accounts in one protocol~\citep{hove2005experiences,seaman1999qualitative}.} The interview comprises four sequential, timed parts:
\begin{enumerate}
    \item \textbf{Background} (5~min): professional experience, domain, organisation size, and prior RA experience.
    \item \textbf{Gap validation} (15~min): each of the six knowledge gaps was presented to the participant, who rated its significance on a 5-point Likert scale~\citep{likert1932technique} and gave qualitative commentary, including examples from their own experience.
    \item \textbf{Priority ranking} (15~min): the five priorities were presented simultaneously. \green{Participants gave a forced ranking from most to least important, explained their top choice, identified any irrelevant priorities, and suggested missing research questions. Forced ranking elicits discriminative preferences that rating scales alone can miss, complementing the relevance-rating instrument of} \citet{lo2015practitioners}.
    \item \textbf{Open discussion} (5~min): participants shared additional observations and suggestions for making RA research more useful to practice.
\end{enumerate}
All interviews were audio-recorded with informed consent and transcribed verbatim, following the ethical guidelines of \citet{strandberg2019ethical}. 

\subsubsection{Step 2.2: Thematic Analysis}
\label{subsubsec:p2-analysis}

Transcripts were analysed using the six-phase thematic analysis of \citet{braun2006thematic} with a hybrid deductive/inductive codebook~\citep{seaman1999qualitative}. \green{Deductive codes came from Phase~1 and, inductive codes captured additional themes. The codebook is in} Appendix \ref{appsub:codebook}. \green{Likert ratings and rankings were summarised with descriptive statistics, and agreement on rankings assessed with Kendall's coefficient of concordance ($W$)~\citep{wohlin2012experimentation}.}
\green{One author coded the transcripts and another reviewed the analysis. The deductive codebook was fixed before analysis. We report prevalence counts for the three additional emergent constructs and use verbatim quotations to illustrate the interpretations. Coded summaries and analysis scripts are provided in the replication package.}

\subsubsection{Step 2.3: Meta-Inference}
\label{subsubsec:p2-metainference}

\green{The final step of Phase~2 cross-analyses the Phase~1 literature-derived agenda against the Phase~2 practitioner-ranked priorities. Because this step draws on both phases, its integration mechanisms and the resulting reframings Rf1--Rf3 are described together with the cross-phase procedure.} %
\green{These two phases are integrated in three ways. \emph{Probe development} converts gaps G1--G6 into Likert significance probes and priorities P1--P5 into forced-ranking targets. \emph{Deductive codebook seeding} uses the Phase~1 outputs as the first layer of the Phase~2 coding frame. \emph{Joint displays} juxtapose literature-based evidence descriptions and types with practitioner-derived gap-significance ratings and priority ranks, realised as Table~\ref{tab:joint-display}, one row per gap.} \green{At the meta-inference level we cross-analyse both sources for convergence and divergence, structured around the three reframings Rf1--Rf3 reported in Section~\ref{subsec:validation-synthesis}.} 
Appendix \ref{appsub:worked-example} (Table~\ref{tab:worked-example}) illustrates how recorded literature coding connects to gap synthesis and practitioner assessment.
\section{Results}
\label{sec:results}

\green{We organise the results by RQ rather than by data-collection phase, so that each RQ's practitioner-validation finding sits beside the literature evidence it qualifies.} \green{Section~\ref{subsec:phase1-results} reports the Phase~1 synthesis: the evidence distribution across the 57-publication corpus, and how rules GR1--GR3 derived the six gaps, which, together with the cross-cutting research-practice challenge, informed five priorities. Section~\ref{sec:validation} then introduces the validation design and instruments that later subsections draw on: the $N=9$ interview sample, the per-gap Likert ratings, and the forced-ranking exercise. Sections~\ref{sec:evidence} and~\ref{sec:factors} pair the literature evidence for each gap with the practitioner finding for that gap, where one exists. Section~\ref{sec:challenges} covers the cross-cutting challenges. Section~\ref{sec:agenda} presents the agenda (answer to RQ4), how each priority fared under forced ranking, the reframings the practitioner data motivate, and three further emergent findings.}

\subsection{Literature Synthesis and Gap Induction (Phase 1 Results)}
\label{subsec:phase1-results}

\green{Phase~1 asks what the published literature can actually support. We answer in two steps: first we measure how strong the corpus's evidence is, then we apply the admission rules to it to derive the six knowledge gaps.}

\green{\vspace{.2cm}\noindent\textbf{Evidence distribution of the literature corpus.}}

\green{We scored all 57 publications against the rubric in Table~\ref{tab:evidence-rubric}. The recorded scores in Table~\ref{tab:evidence-dist} cluster in the middle bands of this purposive corpus. Just under half the corpus (47.4\%) offers conceptual contributions with limited empirical validation, and 45.6\% offers solid empirical or secondary studies. Experience reports account for 7.0\%. No publication reaches the highest band (9--10). Each band spans two points so that execution quality can separate studies within it (Section~\ref{subsubsec:p1-procedure}). The lower score marks preliminary, conference-level or toy-example work; the higher marks complete disclosure, journal-level scope, or pilot industrial validation.}
\green{This distribution is itself the first finding. In this purposive corpus, frameworks, typologies, and design methods are more prominent than evidence that they work over time. This is the asymmetry the rest of the paper addresses, and it is why the gaps below are gaps in the \emph{evidence} rather than in the supply of architectural ideas.}

\begin{table}[!ht]
\centering
\caption{Distribution of evidence scores across the 57-publication corpus. \green{The recorded scores concentrate in the 5--6 and 7--8 bands in this purposive corpus.} No publication scored below 3 once exclusion criteria were applied.}
\label{tab:evidence-dist}
\small
\begin{tabular}{@{}lrrr@{}}
\toprule
\textbf{Band} & \textbf{Score range} & \textbf{n} & \textbf{\% of corpus} \\
\midrule
\leavevmode\green{Empirical (high)}              & 9--10 & 0  & 0.0\%  \\
\leavevmode\green{Empirical/secondary (solid)}             & 7--8  & 26 & 45.6\% \\
\leavevmode\green{Conceptual (limited validation)}        & 5--6  & 27 & 47.4\% \\
\leavevmode\green{Position/experience report}  & 3--4  & 4  & 7.0\%  \\
\leavevmode\green{Tangential/incomplete}                    & 1--2  & 0  & 0.0\%  \\
\midrule
Total & & 57 & 100.0\% \\
\bottomrule
\end{tabular}
\end{table}

\green{\vspace{.2cm}\noindent\textbf{Application of the gap-induction rules.}}

\green{Applying the independence, non-resolution, and cross-artefact corroboration rules of Table~\ref{tab:gap-rules}, we identified six knowledge gaps (G1--G6).} \green{Table~\ref{tab:gap-priority-trace} links each gap to its related themes and the research priority that addresses it.}

\begin{table*}[ht]
\centering
\caption{\green{Phase~1 gaps, related synthesis themes and research priorities. P4 instead addresses the cross-cutting research-practice gap (Section~\ref{sec:challenges}). All five priorities were formulated before the interviews.}}
\label{tab:gap-priority-trace}
\footnotesize
\setlength{\tabcolsep}{4pt}
\begin{tabular}{@{}p{0.03\textwidth}p{0.4\textwidth}p{0.25\textwidth}p{0.16\textwidth}p{0.08\textwidth}@{}}
\toprule
\textbf{ID} & \textbf{Gap (one-line statement)} & \textbf{\green{Related themes}} & \textbf{Evid.\ type} & \textbf{Addr.\ by} \\
\midrule
G1 & Knowledge transfer is the most-cited goal but lacks controlled outcome measurement. & Industry adoption; knowledge capture; RA description quality & Surveys, SMSs & P3 \\[2pt]
G2 & A consistent gap exists between sought and achieved benefits, with no well-established explanation. & RA success/failure modes; industry adoption & Surveys, SMS & P3 \\[2pt]
G3 & \leavevmode\green{\hypersetup{linkcolor=revgreen,citecolor=revgreen}Generalisable causal evidence for RA adoption and realised quality remains limited despite single-RA outcome evidence.} & Quality attributes; evaluation methods; tactics-patterns & SMSs, foundational & P3 \\[2pt]
G4 & \textnormal{\green{Literature comparison: conditions under which standardisation-vs-facilitation RAs succeed are not characterised.}} & Standardisation-flexibility; RA success/failure & Framework, survey, vision & P2 \\[2pt]
G5 & \leavevmode\green{Angelov et al.'s context-congruence framework lacks prospective predictive validation across adoption instances.} & RA success/failure; domain-specific vs.\ agnostic & Framework + applications & P2 \\[2pt]
G6 & Domain-evolution rates and their effect on RA longevity are not investigated longitudinally. & RA sustainability; industry adoption & Vision, SMSs & P5, P1 \\
\bottomrule
\end{tabular}
\end{table*}

\subsection{Practitioner Validation: Design and Instruments}
\label{sec:validation}

This section reports the results of the practitioner-validation study introduced in Section~\ref{sec:methodology}. \green{We organise the findings around the three principal claims the joint evidence supports, rather than by method or by instrument. This follows established conventions for trustworthy qualitative reporting: authenticity, plausibility, and criticality~\citep{goldenbiddle1993appealing}; transparency and self-criticality~\citep{sarker2013qualitative}; contextualisation~\citep{klein1999set}; and explicit assessment of saturation~\citep{guest2006saturation}.} \green{Quantitative results enter the narrative as evidence for, against, or qualifying each claim, after} \citet{lo2015practitioners}, \green{with verbatim transcript anchors inline. The Likert and forced-ranking results provide descriptive context for the qualitative findings. Three more tentative findings are reported separately at the end.} \green{Coded summaries, the quantitative-analysis script, and selected source-to-claim links are provided in the replication package.}

\green{Table~\ref{tab:gap-likert} reports ratings of the original interview prompts, and Table~\ref{tab:rank} reports priority rankings. The G3 and G5 prompts were broader than the final analytical gaps; G4 asked about success and failure rather than comparing RA goals. To preserve anonymity, references to organisations, products, and interviewees in quoted material are replaced by bracketed placeholders. 
}

\begin{table*}[!htbp]
\caption{Per-gap significance ratings (1--5 Likert). Statistics computed on $N$ valid responses; the reduced $N$ on G2 reflects participant-level non-response (I8 answered G2 narratively, without an explicit number). I8's G3 response was an emphatic verbal endorsement (``very hard [to validate]\dots significant'') given without an explicit number; it is coded at the upper endpoint of 5, and the G3 signal is robust to its exclusion ($N=8$, $\mathrm{M}=4.50$, $8/8 \geq 4$). The forced-ranking exercise (Table~\ref{tab:rank}, Figure~\ref{fig:heatmap}) was completed by all $N=9$ practitioners.}
\label{tab:gap-likert}
\small
\begin{tabular*}{\textwidth}{@{\extracolsep{\fill}}p{0.50\textwidth}ccccc@{}}
\toprule
\textbf{Knowledge Gap ID and Description} & \textbf{$N$} & \textbf{Mean} & \textbf{SD} & \textbf{Median} & \textbf{$\ge 4$} \\
\midrule
G1: Knowledge transfer outcomes are unmeasured   & 9 & 3.89 & 1.27 & 4.0 & 7/9 \\
G2: Benefit-realisation shortfall is unexplained & 8 & 3.12 & 0.83 & 3.0 & 3/8 \\
G3: Causal chain from RA to quality is unvalidated   & 9 & \textbf{4.56} & \textbf{0.53} & \textbf{5.0} & \textbf{9/9} \\
\textnormal{\green{G4: Standardisation-oriented RA success/failure conditions are unknown}}  & 9 & 2.56 & 1.33 & 3.0 & 3/9 \\
G5: Angelov et al.'s congruence framework lacks validation   & 9 & 3.89 & 1.36 & 4.0 & 6/9 \\
G6: Domain-evolution rates and impact on longevity are uninvestigated & 9 & 4.11 & 1.05 & 4.0 & 7/9 \\
\bottomrule
\end{tabular*}
\end{table*}
\begin{table*}[!htbp]
\caption{Forced-ranking statistics across $N=9$ practitioners. ``Top-1'' counts how many practitioners placed the priority first; ``Fund-1'' is the single-priority funding choice elicited at the close of the priority-ranking part of the interview (8 of 9 practitioners responded).}
\label{tab:rank}
\small
\begin{tabular*}{\textwidth}{@{\extracolsep{\fill}}p{0.50\textwidth}cccc@{}}
\toprule
\textbf{Research Priority (P1--P5)} & \textbf{Mean Rank} & \textbf{SD} & \textbf{Top-1} & \textbf{Fund-1} \\
\midrule
P1: Longitudinal studies of adoption trajectories & \textbf{2.44} & 1.59 & 3/9 & 3/8 \\
P2: Empirical validation of congruence framework & 4.00 & 0.87 & 0/9 & 0/8 \\
P3: Quantification of benefits and actual costs & \textbf{2.44} & 1.42 & \textbf{4/9} & 3/8 \\
P4: Behavioral decision-making and desire paths & \textbf{2.44} & 1.01 & 1/9 & 1/8 \\
P5: Domain-specific effectiveness patterns & 3.67 & 1.50 & 1/9 & 1/8 \\
\bottomrule
\end{tabular*}
\end{table*}

\green{\vspace{.2cm}\noindent\textbf{Saturation and trustworthiness.}}
\label{subsec:saturation-and-trustworthiness}

\begin{figure}[htbp]
\centering
  \begin{tikzpicture}[scale=0.9, every node/.style={font=\footnotesize}]
  \definecolor{cumcolor}{RGB}{0, 102, 204}    %
  \definecolor{satcolor}{RGB}{102, 102, 102}  %

  \draw[gray!20, xstep=1.0, ystep=0.5] (0,0) grid (9.5, 4.5);

  \draw[->, >=stealth, thick] (0,0) -- (10.0,0) node[right, font=\scriptsize\bfseries] {Interview Order};
  \draw[->, >=stealth, thick] (0,0) -- (0,4.8) node[above, font=\scriptsize\bfseries, align=center] {Cumulative Count of\\Unique Sub-codes};

  \foreach \y/\lbl in {0.5/2, 1.0/4, 1.5/6, 2.0/8, 2.5/10, 3.0/12, 3.5/14, 4.0/16, 4.5/18} {
    \draw (2pt, \y) -- (-2pt, \y) node[left, font=\tiny\bfseries] {\lbl};
  }
  \node[left, font=\tiny\bfseries] at (0,0) {0};

  \foreach \x/\lbl in {1.0/I1, 2.0/I2, 3.0/I3, 4.0/I4, 5.0/I5, 6.0/I6, 7.0/I7, 8.0/I8, 9.0/I9} {
    \draw (\x, 2pt) -- (\x, -2pt) node[below, font=\tiny\bfseries] {\lbl};
  }

  \draw[dashed, satcolor, ultra thick] (7.0, 0) -- (7.0, 4.6);
  \node[rotate=90, anchor=south, font=\tiny\itshape\bfseries, color=satcolor] at (7.0, 1.4) {\green{Low new-code yield (I7)}};

  \draw[ultra thick, cumcolor, mark=*] plot coordinates {
    (1.0, 1.25)
    (2.0, 2.0)
    (3.0, 2.5)
    (4.0, 3.0)
    (5.0, 3.25)
    (6.0, 3.5)
    (7.0, 3.5)
    (8.0, 3.5)
    (9.0, 3.75)
  };
\end{tikzpicture}
\caption{\green{Cumulative unique inductive sub-codes by interview order. No new sub-codes appeared at I7 or I8; one appeared at I9, indicating low new-code yield.}}
\label{fig:saturation}
\end{figure}
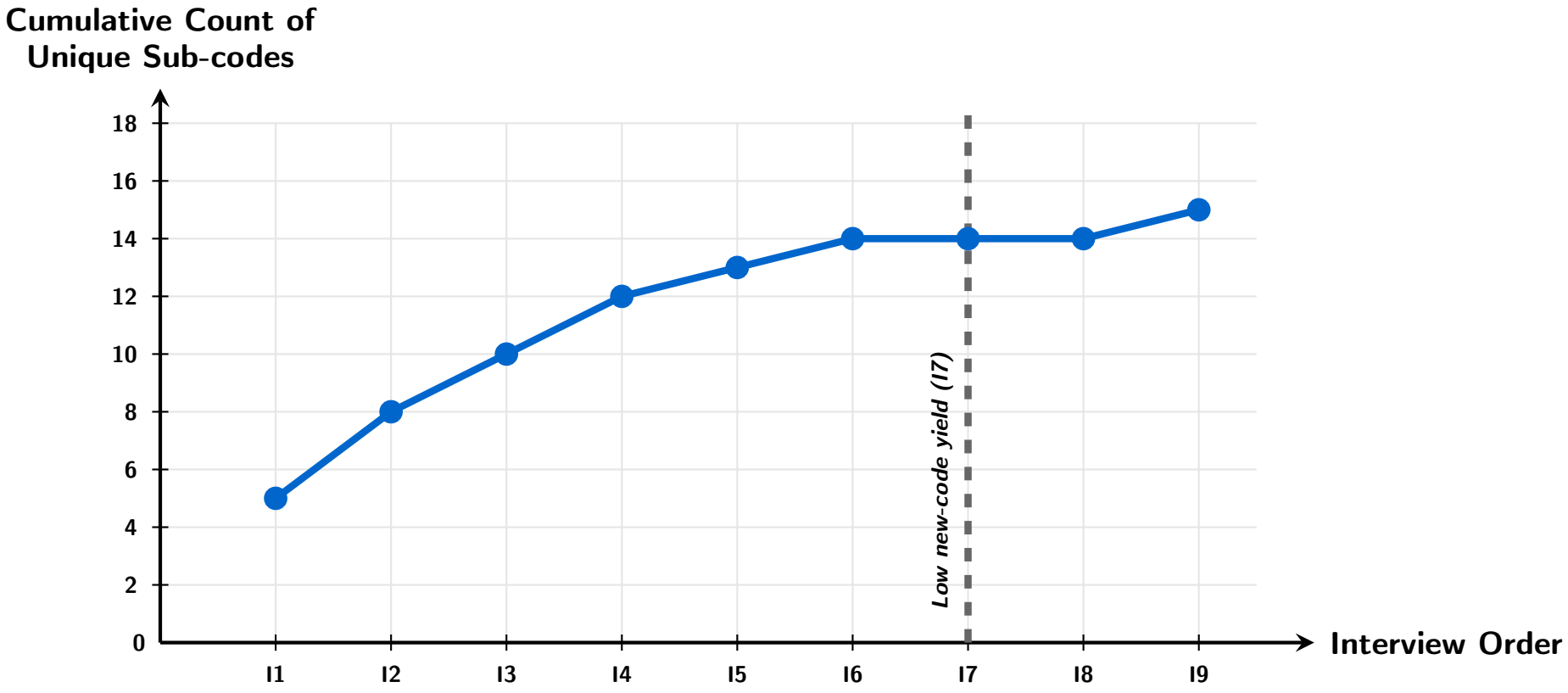

Following \citet{guest2006saturation}, we tracked the new sub-codes introduced by each interview (Figure~\ref{fig:saturation}). \green{No new sub-codes appeared at I7 or I8, and one appeared at I9. We therefore describe saturation as approximate.}
\green{Trustworthiness is supported by verbatim quotations, reviewed by another author, and attention to contrasting practitioner accounts. The replication package provides coded summaries and selected source-to-claim links.
}

\subsection{Claimed Benefits and Empirical Evidence (RQ1 \& RQ2)}
\label{sec:evidence}

This section addresses RQ1 (\emph{What benefits have been attributed to RAs?}) and RQ2 (\emph{What empirical evidence exists regarding these claimed benefits?}) together. \green{We interleave them because they are tightly coupled: a claimed benefit can only be appraised against the evidence that does or does not support it.} \green{For each benefit, we state the theoretical claim (RQ1), assess the available evidence (RQ2), and name the \emph{knowledge gap} the shortfall leaves. Those gaps are the foundation of the research agenda in Section~\ref{sec:agenda}.}

\subsubsection{\green{Knowledge Transfer, Reuse, and Standardisation}}
\label{subsec:knowledge}

\green{\emph{Grouping rationale.} These three claims (i.e., knowledge transfer, reuse, and standardisation that RA can promote) share one mechanism: each is realised by \emph{codifying architectural knowledge once so it need not be rediscovered}. The source survey records intended benefits separately; for compliance with a standard, it reports the intended benefit but does not ask whether it was achieved~\citep{angelov2014survey}. We place standardisation here because learning and following shared conventions is a form of knowledge transfer. Interoperability is treated separately (Section~\ref{subsec:interoperability}) because it is a \emph{runtime property of a system}, not a property of what an architect learned, and is evidenced against quality-attribute instruments instead.}

RAs have been proposed as vehicles for transferring accumulated architectural knowledge~\citep{cloutier2010concept,angelov2012framework}. \green{The rationale is that a successful decision, once documented, can be applied to similar systems without each project rediscovering it~\citep{avgeriou2003architectural}.} \green{Knowledge sharing is indeed the dominant stated goal.} The systematic mapping study by \citet{garces2021three} reports facilitation as the \emph{primary} goal of about 73.5\% of documented RAs, against 26.5\% for standardisation. \green{These are mutually exclusive \emph{primary}-goal classifications, so an RA counted under one may still pursue the other secondarily.} \green{What is missing is outcome evidence: prior studies note that empirical assessments of the knowledge transfer actually achieved remain limited}~\citep
{angelov2012framework,galster2011empirically}. \green{Industrial experience with an embedded-software RA shows one mechanism behind that, where discrepancies between an RA and the architectures instantiated from it obstruct transfer between them~\citep{graaf2014reference}.}

\green{Who produces RAs compounds the problem. For the survey item on the origins of RAs used, 4\% of respondents selected research organisations and 63\% selected their own organisations~\citep{angelov2014survey}.} \green{Domain analyses agree. In Cloud of Things,} \citet{dias2020cot} \green{found 7 of 8 RAs academically authored with no community adoption mechanism. In Ambient Assisted Living,} \citet{garces2020aal} \green{found the most successful RAs, those achieving both completeness and congruence, came from industry-academia cooperation, which suggests effective transfer needs engagement from producers and consumers alike.}

\green{Even the vocabulary is unsettled.} \citet{angelov2014survey} \green{found 34\% of practitioners reporting no common interpretation of the term ``software reference architecture'', with some offering TOGAF, ITIL, or Zachman as examples, conflating RAs with enterprise architecture frameworks.}

\knowledgegap{1}{While knowledge transfer is the most frequently stated goal, we lack controlled studies measuring actual knowledge transfer outcomes.}

\subsubsection{Development Effort Reduction}
\label{subsec:effort}

A frequently cited benefit is reduction in architectural design effort~\citep{angelov2012framework,cloutier2010concept}. By providing pre-designed structures and established patterns, RAs may reduce the design space that architects must explore~\citep{cloutier2010concept}.

Quantitative evidence is sparse, and the practitioner survey by \citet{angelov2014survey} remains a principal source. \green{For design effort, 61\% reported seeking to speed up design work and 35\% reported achieving it, a 26-percentage-point difference.}

\green{Designer--user misalignment may partly explain it.} \citet{angelov2014survey} \green{found that} 42\% of RA designers aimed ``to provide a high quality design solution for an innovative application,'' \green{against only 7\% of users: designers optimise for innovation while users want practical guidance.}

\green{Later work reproduces the pattern without explaining it.} Among 51 AUTOSAR practitioners, reuse (80\%) and standardisation (88\%) were the most-cited benefits, against complexity (65\%), initial investment (59\%) and learning curve (51\%) as drawbacks~\citep{martinez2015autosar}. \green{A nine-RA industrial case study likewise found designers and users perceiving reduced development costs through reuse, alongside a learning curve reported by 63\% of participants~\citep{martinez2017reference}. Both capture perceptions, not measured outcomes, and a mapping of 139 RA-evaluation studies confirms that no standardised outcome measure has emerged~\citep{moreira2026evaluated}. The reviewed sought-versus-achieved baseline remains the 2014 survey. The absence of a newer comparable baseline is part of G2.}

\knowledgegap{2}{\green{The difference between reported sought and achieved benefits (26 percentage points for design effort in the source survey) lacks a well-established explanation.}}

\green{Estimating effort savings requires a credible comparison with development without the RA. P3 therefore proposes collecting pre-adoption baselines and using matched comparisons (Section~\ref{sec:agenda}).}

\green{Where adoption predates the research, comparisons across components adopted at different times or against a non-adopting unit offer feasible, though less controlled, alternatives. G2 asks what explains the sought-versus-achieved shortfall reported by \citet{angelov2014survey}.}

\subsubsection{Quality Attribute Achievement}
\label{subsec:quality}

RAs have been proposed as mechanisms for promoting quality attribute achievement by encoding proven approaches to concerns such as performance, security, and modifiability~\citep{bass2012software,kazman2000atam}. \green{Establishing that relationship empirically has proved difficult}~\citep
{angelov2014atamr,kazman2000atam}. \green{The reason is structural: an RA may encode quality-promoting patterns~\citep{avgeriou2003architectural}, but whether those qualities are realised depends on implementation decisions taken after instantiation~\citep{kazman2000atam}.}

\green{Recent work narrows the gap without closing it. A controlled experiment showed a purpose-built RA measurably improving modifiability across five change scenarios, in a single web-personalisation case~\citep{cobaleda2016modifiability}. Model-driven conformance checking can now verify automatically that a concrete architecture complies with an RA's quality-relevant decisions~\citep{bucaioni2022compliance}. The experiment supplies limited outcome evidence; conformance checking supplies structural evidence. G3 concerns generalisability across organisations and contexts.}

\knowledgegap{3}{\green{Generalisable causal evidence linking RA adoption to realised quality attributes across organisations and contexts remains limited.}}

\subsubsection{\green{Finding 1: Measurement Instrumentation as a Reported Practical Barrier}}
\label{subsec:finding-measurement}

\begin{figure}[!htbp]
\centering
\includegraphics[width=0.75\linewidth]{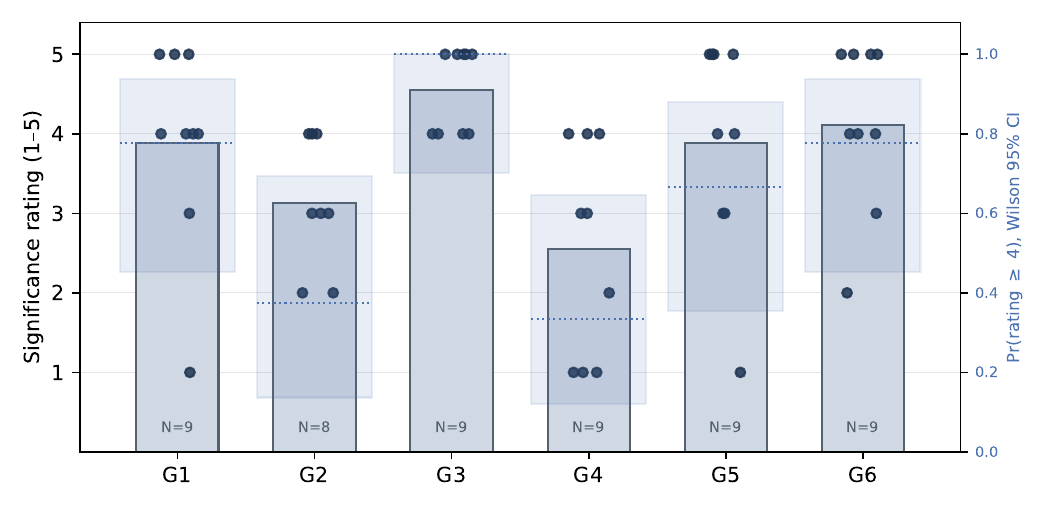}
\caption{Per-gap significance ratings (1--5 Likert). Jittered participant ratings (points) and group means (bars) on the left axis; on the right axis, the observed proportion rating $\geq 4$ (dotted line) with an \green{illustrative, model-based 95\% Wilson interval (shaded band)}.}
\label{fig:likert}
\end{figure}

\green{G3 received the strongest significance ratings ($\mathrm{M}=4.56$, $\mathrm{SD}=0.53$, median $=5.0$), with all nine participants who coded scores at least 4 (Table~\ref{tab:gap-likert}, Figure~\ref{fig:likert}). Excluding the verbal response coded at 5 leaves a mean of $4.50$. The illustrative, model-based 95\% Wilson interval has a lower bound of $0.70$ for the nine coded responses~\citep{wilson1927probable}. G1 was also rated highly ($\mathrm{M}=3.89$). The interviews help explain the practical concerns behind these ratings.}

\green{The interview accounts point to missing \emph{measurement instrumentation} as a practical barrier to assessing RA benefits.} I7 (Table~\ref{tab:demographics}) asked to rate the knowledge-transfer gap, scored it 5, and framed the difficulty as measurement: \emph{``the biggest issue here is measuring performance, right? which is what this kind of speaks to a measuring outcome.''}\footnote{Practitioner quotations in this section are reproduced verbatim from the transcripts. \green{Editorial conventions: \texttt{[\dots]} marks elision; square brackets enclose insertions needed for grammar; and a bracketed leading letter (e.g.\ \texttt{[T]he}) marks a quotation that begins after a colon where the original was mid-sentence.} \green{No paraphrasing is applied to the quotations reproduced in this section}; minor speech disfluencies (``um'', ``you know'') are silently removed only when they impede readability.}
I8 also had the same opinion about G3, from the position of an architect defending an adoption decision to non-architectural stakeholders: \emph{``The engineers know that it's better and safer and quicker. [\dots] for me to be able to go to the board of directors and go hey look here is proof that this reference architecture has improved our meantime to release [\dots] I don't think we would track it. Uh it's very hard to track that.''}

I9 asked how the congruence-validation gap (G5) could be approached at all, reached for the same instrumentation-first move: \emph{``[H]ow would I operationalize this? [\dots] by asking the adopters of reference architecture about their intentions with the adoption and afterwards ask them again whether they have uh fulfilled those intentions [\dots]''}
\green{We call this reported lack of outcome instrumentation the \emph{measurement void}.}

\green{These accounts connect G1 and G3 through a shared concern with untracked outcomes: knowledge transfer for G1 and quality outcomes for G3. They motivate developing measurement infrastructure alongside the business cases and empirical evidence called for by \citet{martinez2017reference}.}

\subsubsection{\green{Interoperability}}
\label{subsec:interoperability}

In domains where multiple systems must interact, RAs have been proposed as a means of achieving interoperability through shared architectural conventions~\citep{angelov2012framework}. \green{We treat interoperability as a quality-attribute-like outcome rather than a knowledge-transfer outcome. In the source survey, 55\% reported seeking interoperability and 37\% reported achieving it~\citep{angelov2014survey}, an 18-percentage-point difference. Standardisation as knowledge transfer is discussed in Section~\ref{subsec:knowledge}.}
\green{Evidence from standardisation-oriented RAs in industrial automation and healthcare suggests those benefits are achievable, but only when an RA comes with conformance mechanisms and industry-wide adoption~\citep{angelov2008towards,angelov2012framework}.}

\green{Domain analyses sharpen the picture. In Industry 4.0,} \citet{nakagawa2021industry40} \green{examined the six major RAs: IIRA, RAMI 4.0, IVRA, SITAM, LASFA, and IBM Industry 4.0. At the time of that analysis, all six were classified as preliminary rather than classical because use of Industry 4.0 systems in factories still needed to mature. The authors examined three sustainability factors that may indicate future success, without assuring it: alignment with current practices and technologies, regular updates, and consortium support.} \green{Long-lived counterexamples show the scale of investment involved. AUTOSAR has run almost 20 years across four development phases and 20,000+ requirements; ARC-IT 26 years across nine versions and 6,000+ requirements. Both were sustained by large consortia~\citep{nakagawa2023ch9}.}

\knowledgegap{4}{Conditions under which standardisation-oriented RAs succeed versus fail require systematic investigation.}

\subsubsection{\green{Finding 2: Codification Alongside Discovery as a Testable Proposal}}
\label{subsec:finding-codification}

\green{G4 drew the lowest mean rating ($\mathrm{M}=2.56$) and contrasting practitioner accounts. Three participants (I2, I5, and I9) received coded ratings of 4; I3, I4 and I8 rated it at the floor (Table~\ref{tab:gap-likert}). Its spread was the second widest ($\mathrm{SD}=1.33$, behind G5 at $1.36$). We develop these contrasts into a testable \emph{implementer--codifier asymmetry}.} \green{The four participants who put G4 at or near the floor were I3, I4, I6, and I8, and their reasoning differed.} \green{I8 explicitly claimed practical knowledge:} \emph{``I think we do know the conditions under which they succeed or fail. [\dots] Once you've got experience in implementing designing a reference architecture I think you will know why they work or not.''} \green{I3 (airline) and I4 (fintech) rated G4 = 1 for distinct reasons: (i) I3 located standardisation in portfolio management rather than RA use; and (ii) I4 cited time, budget, skills and scaling constraints. I6 rated G4 as 2 and discussed IT4IT and CSDM through applicability, utility, and simplicity.} \green{I9 emphasised context and the academic importance of understanding G4, while questioning whether it could be closed in all circumstances; his context-dependent response of 3--5 was coded as 4.} \green{Our synthesis distinguishes two questions:} ``\textit{is the knowledge missing inside the firm?}'' \green{and} ``\textit{has the knowledge been codified into a form the academic record can use?}''

\green{We propose \emph{codification} alongside \emph{discovery} and empirical testing for G4. Think-aloud protocols, contextual inquiry, and structured retrospectives could elicit claimed tacit knowledge; further studies must test its validity and limits. In open discussion, I9 advocated industrial engagement:} \emph{``we should really be aware of not to get into belly button staring [\dots] So you stay in your own confinement as academic researchers and you miss the link to industrial practice.''} \green{This discovery--codification distinction may also inform research on G2.}

\subsection{Factors Influencing RA Effectiveness (RQ3)}
\label{sec:factors}

Having catalogued claimed benefits and assessed their empirical support (Section~\ref{sec:evidence}), we now turn to RQ3: \emph{What factors influence the effectiveness of RAs?} Understanding these factors is essential because the knowledge gaps identified above suggest that RA benefits are not unconditional: they depend on moderating conditions. We organise the identified factors into five categories---contextual congruence, domain maturity, stakeholder involvement, documentation quality, and organisational readiness---discussed in the next sections. Where the evidence is insufficient to draw definitive conclusions, we identify additional knowledge gaps that further motivate the research agenda.

\subsubsection{Contextual Congruence}
\label{subsec:congruence}

\citet{angelov2012framework} proposed congruence among an RA's context, goals, and design as relevant to its prospects of success. \green{Their framework defines five types of congruent RA through alignment among three dimensions: context (intended use, defining stakeholders and timing), goals (standardisation or facilitation), and design (content, detail, concreteness and representation). An RA whose intended context is never characterised is correspondingly hard to apply well.} \green{The framework proposes better chances of success for congruent RAs. Its retrospective analysis of 24 RAs, including CORBA, HLA, and ANSI-SPARC, linked departures from congruent types to reported shortcomings~\citep{angelov2012framework}.}
\green{Later studies have applied the framework as an analytical lens, which gives it preliminary cross-domain support. In Cloud of Things,} \citet{dias2020cot} \green{found just one of eight RAs congruent (Type~3), the other seven mismatched on goals, context, or design. In Ambient Assisted Living,} \citet{garces2020aal} \green{assessed 24 RAs and reference models and found five (20.8\%) with no congruence between goals, context, and design, with preliminary facilitation-oriented designs (Type~5) among the most common classifications. In Industry 4.0,} \citet{nakagawa2021industry40} \green{classified all six major RAs as preliminary at the time of their analysis. The recurring picture is of academic designs not yet validated in practice.}

\green{These applications of that framework provide retrospective assessments rather than prospective tests of RA adoption outcomes. The unresolved question in G5 is whether the framework can predict an adoption outcome before it occurs; we found no such prospective test in the reviewed corpus.}

\knowledgegap{5}{\green{Angelov et al.'s RA-context congruence framework lacks prospective predictive validation of adoption outcomes.}}

\green{\emph{On G5's practical relevance.} G5 is the gap whose business relevance is most open to question, and our own data support that scepticism rather than dispelling it. Practitioners rated G5 significant ($\mathrm{M}=3.89$, $6/9\ge 4$), yet placed P2, the priority addressing it, last of five on every measure elicited. No practitioner placed it first, and none chose it for single-priority funding (Tables~\ref{tab:gap-likert} and \ref{tab:rank}). }

\green{This split distinguishes perceived significance from relative priority. P2 received the highest numerical mean rank and no first-place or funding choices. We nevertheless include contextual analysis in the proposed research sequence because it supports the interpretation of adoption outcomes (Section~\ref{sec:agenda}).}

\subsubsection{Domain Maturity, Stakeholder Involvement, Documentation Quality, and Organisational Readiness}
\label{subsec:domain}

The maturity and stability of the target domain influence RA applicability~\citep{angelov2008towards,cloutier2010concept}. \citet{angelov2008towards} note that in mature domains with established practices, classical RAs that codify existing knowledge may apply. In contrast, in rapidly evolving domains, RAs risk encoding obsolete patterns~\citep{angelov2012framework,cloutier2010concept}.

\green{We discuss stakeholder involvement, documentation quality and organisational readiness as contextual factors affecting RA effectiveness.}
\green{On \textbf{stakeholder involvement},} the systematic mapping study by \citet{garces2021three} found associations between involvement and RA maturity: 77\% of RAs reaching high maturity, meaning application in industrial settings, had industry involvement in their development. \green{Industry participation therefore appears to make practical application more likely than purely academic development does.} \green{On \textbf{documentation quality}, several systematic studies have quantified the shortfall.} \citet{valle2020approaches} identified 21 RA-description approaches, most at low Technology Readiness Levels (TRL~2--4 on the 9-point EC scale) and only one reaching TRL~6. \green{Of those, 42\% describe architectures at high abstraction, few adhere to ISO/IEC~42010, and only one each addresses interoperability or architectural dynamism concretely.} \citet{nakagawa2023ch2} report that ${\sim}80\%$ of existing RAs were created without a systematic process. \green{Practitioners report the consequences:} \citet{angelov2014survey} \green{found 23\% citing bad documentation, and among those reporting documentation problems, 69\% cited missing application guidelines, 62\% missing viewpoints, and 54\% absent quality-attribute specifications.} \green{On \textbf{organisational readiness}, architectural maturity, governance mechanisms, and receptiveness to external guidance all shape how design is carried out in practice~\citep{hofmeister2007general}. Case-study evidence adds that organisations new to RAs face substantial learning curves~\citep{martinez2017reference}.}

\knowledgegap{6}{Domain evolution rates and their impact on RA longevity require longitudinal investigation.}

\subsubsection{\texorpdfstring{\green{Finding 3: Domain as a Candidate Influence on Gap Significance and Priority Ordering}}{Finding 3: Domain as a Candidate Influence on Gap Significance and Priority Ordering}}
\label{subsec:finding-domain}

\begin{figure}[!htbp]
\centering
\includegraphics[width=0.55\linewidth]{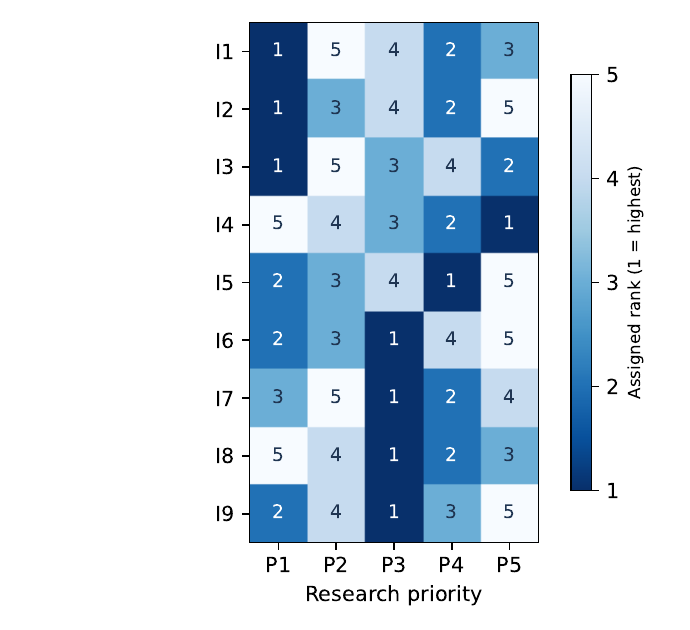}
\caption{Priority-ranking matrix. Rows list individual participants (I1--I9); columns represent research priorities (P1--P5). Cell numbers represent assigned ranks (1 = highest rank, darker shade).}
\label{fig:heatmap}
\end{figure}

\green{The third finding concerns variation rather than agreement.} \green{Three distributions matter. G5 (about the congruence framework) carries the study's largest standard deviation ($\mathrm{SD}=1.36$, with ratings spanning 1 to 5). G6 (about domain evolution) carries the second-highest mean ($\mathrm{M}=4.11$, $7/9 \geq 4$, behind only G3). And the forced-ranking matrix (Figure~\ref{fig:heatmap}) shows weak global agreement on priority order.} A Friedman test on the full ranking matrix yields Kendall's coefficient of concordance $W=0.237$ ($\chi^{2}(4)=8.53$, $p=0.074$, $N=9$, $k=5$), \green{so the null hypothesis of no concordance cannot be rejected at $\alpha=0.05$.}

\green{Read alongside the interviews, the dispersion motivates a contextual hypothesis. The selected accounts below foreground scope, workload growth, and domain context.} I6, on G5, framed architectural scope in domain-spanning terms: \emph{``the size of the scope I would say rather [\dots] if you want to have a reference architecture that includes various business processes data models and so on and so on it's it's uh more complex than just if you have [\dots] a reference architecture of maybe a certain integration uh approach right [\dots].''} \green{The high dispersion on G5 is consistent with the context-dependent framing of congruence in \citet{angelov2012framework}.}

I7, rating G6 a 4, described customer uptake and growth-related operational risk: \emph{``[Y]ou don't always know what the customer uptake is going to be [\dots] once your rate of growth exceeds a certain measurable [\dots] impact, you can get into a lot of trouble very, very quickly.''} \green{I9, comparing technology-domain with administrative-domain RAs, contrasted them on direction of abstraction: upward from technology, or downward from policy to technology, which often fails.}

\green{The rankings show several descriptive patterns (Table~\ref{tab:rank}). P1 and P3 are the only priorities receiving more than one first-place vote. P2 has the highest numerical mean rank (4.00), with no first-place or single-priority funding choices. P1, P3, and P4 share the lowest mean rank (2.44). Weak overall concordance prevents a clear inferential ordering of the priorities.}

\green{The qualitative accounts motivate testing domain as a \emph{candidate moderating variable}. The congruence framework already treats RA effectiveness as architecture-context fit~\citep{angelov2012framework}; future research could distinguish domain conditions from organisational context. The present sample cannot separate domain effects from individual differences.}

\subsection{Cross-Cutting Challenges}
\label{sec:challenges}

\green{Four problems recur across the six gaps rather than sitting inside any one of them: \textit{RA evaluation is hard}, \textit{RA adaptation is hard}, \textit{RA maintenance is hard}, and \textit{research on RA does not reach practice}. We discuss how they may complicate efforts to close the gaps.} We also discuss these four problems from the perspective of \green{\emph{four cross-cutting challenges.} These challenges concern benefit claims (RQ1--RQ2), effectiveness factors (RQ3), and the agenda (RQ4).
We discuss them separately from G1--G6 as conditions that make the gaps hard to close.} \green{In particular, documentation quality and stakeholder involvement are discussed under RQ3 in Section~\ref{sec:factors}.}

\vspace{.2cm}\noindent\textbf{Evaluation Difficulty}
\\*
\green{
Traditional software architecture evaluation methods require adaptation for RA. ATAM~\citep{kazman2000atam} and SAAM~\citep{kazman1994saam} were built for software architectures with defined stakeholders and measurable quality requirements. An RA can have both, but their deployment-specific details may remain open because it spans a class of systems.} \citet{angelov2014atamr} identified four problems that block direct application of ATAM to RAs. \green{First, an RA's generic nature makes scenario generation difficult. Second, there may be no single, clearly defined stakeholder group for all intended applications, complicating ATAM's stakeholder-centric elicitation phase. Third, aggregated RAs yield trivial analysis, because single-style quality-attribute effects are already documented. Fourth, RAs need their architectural qualities assessed, such as applicability, acceptability, and understandability, and ATAM does not address these.} \green{Their ATAM/R adds five adaptations and five extensions, yet the authors still call it a ``prototype method'' needing further elaboration.} \green{The problem is not confined to ATAM.} \citet{sobhy2021uncertainty} reviewed 48 studies on architecture evaluation under uncertainty and found 80\% at early maturity on the Redwine--Riddle technology-maturation model~\citep{redwine1985software}. \green{They argue for \emph{continuous} evaluation, running from design time throughout a system's life; no one has yet explored that paradigm for RAs.}
\green{The practice has used diverse evaluation approaches. For instance, \emph{Terramycelium} RA~\citep{ataei2025terramycelium} was evaluated with design-science case-mechanism experiments and expert panels, while other RAs in the same domain use architectural prototyping with ATAM, or multi-case thematic analysis. Such methodological diversity can complicate cross-study comparisons relevant to G1--G4.}

\vspace{.2cm}\noindent\textbf{Adaptation Complexity}\\*
Adapting an RA to a specific context involves design decisions the RA cannot fully specify~\citep{galster2011handling}. \green{Two studies show where the effort goes.} From industrial experience, \citet{graaf2014reference} report that instantiation becomes complicated when an RA leaves realisation guidance implicit, in their ``floating'' scenarios, and when conformance and deviation are not documented. \green{A field study instantiating a variability-management RA (VMTools-RA) into a concrete product-line architecture found the same at the practitioner level, while that work was substantial, time-consuming, and error-prone~\citep{allian2023vmtools}. That instantiation also left users without control over data that downstream product-line activities needed~\citep{silva2022field}.}

\vspace{.2cm}\noindent\textbf{Maintenance and Evolution}\\*
RAs require maintenance as domains evolve. \citet{garces2021three} observe that the mechanisms and resources for maintaining RAs over time are not always established, with only 21.6\% of analysed RAs reaching the maturity levels associated with industrial application.

\vspace{.2cm}\noindent\textbf{Research-practice Gap}\\*
\green{Practitioners do not reject software architecture research, but they seem to consider it inapplicable.} \citet{cavalcante2025relevance} interviewed 12 experienced practitioners assessing 96 software-architecture papers. \green{Most judged the research necessary in principle, but criticised its limited generalisability, its limited added value over existing tools and practice, and its focus on context-specific solutions. These concerns may also affect RAs, whose intended use spans contexts.} \green{The starkest figure is the one already noted in Section~\ref{subsec:knowledge}: only 4\% of respondents to the survey item on RA origins reported using RAs from research organisations~\citep{angelov2014survey}.}

\subsection{Research Agenda (RQ4)}
\label{sec:agenda}

\green{This section addresses RQ4:} \emph{\green{What research agenda follows from the identified gaps and practitioners' assessments of five priorities?}} \green{The Phase~1 of our research method found the six knowledge gaps (G1--G6 in Table~\ref{tab:gap-likert}) and the five priorities (P1--P5 in Table~\ref{tab:rank}), as presented previously in  Section~}\ref{sec:validation}, that are the basis of our research agenda. %
\green{These priorities are not an arbitrary list. Three priority rules (PR) make the gap-to-priority mapping explicit: (i) \textbf{PR1 (coverage):} every admitted gap must be addressed by at least one priority, so no gap is induced and then quietly dropped; (ii) \textbf{PR2 (research-stream distinctness):} gaps share a priority when closing them needs the same research instrument, and split when they need different ones; a priority is therefore a method commitment, not a topic label; and (iii) \textbf{PR3 (single-gap sufficiency):} one gap may yield two priorities if it implies two distinct instruments, which is why G6 is given both P1 and P5.}

\green{Applying these three rules to the six gaps resulted in three groupings, which account for four of the five priorities. First, G1, G2, and G3 concern limitations in outcome measurement, for benefits, shortfalls and quality attributes, respectively, so they form one outcome-measurement stream: \textit{P3 (Quantification of Benefits and Costs)}. Second, G4 and G5 both concern whether theoretical alignment holds in practice, giving a context-testing stream: \textit{P2 (Empirical Validation of Contextual Success Factors)}.
The third grouping contains only G6, which concerns temporal evolution and implies two instruments, so it yields both \textit{P1 (Longitudinal Studies of Adoption Outcomes)} and \textit{P5 (Domain-Specific Effectiveness Patterns)}.}

\green{The remaining priority, P4, comes from elsewhere. The cross-cutting \emph{research-practice gap} of Section~\ref{sec:challenges} carries a behavioural dimension no single gap isolates. Only 4\% of respondents to the survey item on RA origins reported using RAs from research organisations~\citep{angelov2014survey}, and practitioners judge architecture research to add little over existing practice~\citep{cavalcante2025relevance}. Both concern how architects discover, appraise, and select an RA, not what an RA contains. We therefore formulated} \textit{Priority P4: Decision-Making Behaviour in RA Adoption} \green{in Phase~1, before any interview, as the fifth forced-ranking card. Its wording was} \emph{``decision-making behaviour: how practitioners decide to adopt or reject an RA''}\green{. All nine participants ranked it in that form, and Phase~2 enriched it with the desire-path account of Section~\ref{subsec:additional-findings} rather than creating it.}

\green{Table~\ref{tab:gap-priority-trace} records the resulting map, which satisfies PR1 by construction: all six gaps appear, and every priority traces to a gap except P4. Table~\ref{tab:agenda} summarises the agenda discussed below.}

\vspace{.2cm}\noindent\textbf{Priority 1: Longitudinal Studies of Adoption Outcomes}

Only 21.6\% of the RAs in the mapping were classified in the two highest maturity levels~\citep{garces2021three}; the remaining 78.4\% were classified at lower levels. This distribution motivates lifecycle tracking of adopting organisations.

\researchpriority{1}{Longitudinal studies that track RA adoption from the initial decision through implementation, deployment, and long-term use, documenting decision factors, adaptation processes, realised benefits, and reasons for abandonment or sustained use. \green{\emph{Design:} embedded multi-case study over $\ge 18$ months with a pre-registered protocol~\citep{runeson2009guidelines}, the organisation as unit of analysis. \emph{Uses:} P3's baseline instrument, which supplies prospective measures of ``realised benefits'' within this proposed design. \emph{Milestone:} a published adoption-event coding scheme applied to one complete adoption cycle.}}

\begin{table*}[!ht]
\caption{\green{Research agenda: for each priority, the theoretical frame it operationalises, the study design that would advance it, the unit of analysis and measured construct, and a first verifiable milestone. Columns 2--5 present our proposed designs and milestones.}}
\label{tab:agenda}
\footnotesize
\setlength{\tabcolsep}{4pt}
\renewcommand{\arraystretch}{1.15}
\begin{tabularx}{\textwidth}{@{}L{0.105\textwidth} L{0.145\textwidth} Y L{0.155\textwidth} Y@{}}
\toprule
\textbf{Priority} & \green{\textbf{Theoretical frame}} & \green{\textbf{Study design}} & \green{\textbf{Unit / construct}} & \green{\textbf{First verifiable milestone}} \\
\midrule
P1: Longitudinal adoption outcomes & \green{RA maturity levels~\citep{garces2021three}; technology maturation~\citep{redwine1985software}} & \green{Embedded multi-case longitudinal study over $\ge 18$ months, $\ge 3$ organisations, pre-registered protocol~\citep{runeson2009guidelines}} & \green{The adopting organisation over time; time-to-abandonment vs.\ sustained use} & \green{A published adoption-event protocol and coding scheme, applied to one full adoption cycle} \\
\addlinespace[2pt]
P2: Contextual success factors & \green{Congruence framework~\citep{angelov2012framework}} & \green{Prospective predictive validation: classify congruence type \emph{before} outcomes are known, then observe} & \green{The RA--context pair; congruence type as predictor, adoption success as outcome} & \green{A congruence instrument with reported inter-rater agreement, plus pre-registered predictions for $\ge 10$ instances} \\
\addlinespace[2pt]
P3: Benefit and cost quantification & \green{Goal-oriented measurement; quality-attribute evaluation~\citep{kazman2000atam,angelov2014atamr}} & \green{Quasi-experimental matched comparison against pre-adoption baselines, supplementing self-reported benefit estimates and limited single-RA outcome evidence} & \green{The project; design-decision time, defect-injection rate, mean time to release, cost of ownership} & \green{A baseline instrument capturing those metrics in one organisation \emph{before} adoption, so a post-adoption delta becomes computable} \\
\addlinespace[2pt]
P4: Decision-making behaviour & \green{Naturalistic decision making; the desire-path account of Section~\ref{subsec:additional-findings}} & \green{Think-aloud protocols and contextual inquiry during live RA selection; behavioural survey at scale} & \green{Decision points within adoption \emph{trajectories}; discovery and appraisal heuristics} & \green{A coded corpus of $\ge 15$ observed selection episodes, examining mandates, local practices and deliberate choices, including their overlap} \\
\addlinespace[2pt]
P5: Domain-specific effectiveness & \green{Domain maturity and stability~\citep{angelov2008towards}; domain as candidate moderator (Section~\ref{subsec:finding-domain})} & \green{Domain-stratified survey powered to detect a moderation effect, with domain and participant not confounded} & \green{The domain--RA pair; pattern-obsolescence rate, RA longevity} & \green{A sampling frame and power analysis stating the $N$ per domain needed to estimate the moderation} \\
\bottomrule
\end{tabularx}
\end{table*}

\green{We propose coordinating the priorities around P3's baseline instrument. Within this proposed design, P3's baseline instrument supports P1's longitudinal tracking of ``realised benefits'' and addresses the instrumentation difficulties reported in Finding~1 (Section~\ref{subsec:finding-measurement}). P2 and P5 could also use P3's instrument for outcome measurement. P4 can proceed independently, because selection behaviour can be observed without measuring outcomes. Our proposed sequence is \emph{P3 $\rightarrow$ \{P1, P2, P5\}}, with P4 runnable in parallel. We recommend that ordering, rather than the priority numbering, to a group planning work in this area.}

\vspace{.2cm}\noindent\textbf{Priority 2: Empirical Validation of Contextual Success Factors}

The congruence framework~\citep{angelov2012framework} predicts that RA success depends on architecture-context alignment, \green{\hypersetup{linkcolor=revgreen,citecolor=revgreen}but lacks prospective predictive validation of adoption outcomes in the reviewed corpus, despite retrospective assessments;} the field needs predictive, pre-adoption instruments rather than post-hoc failure analyses.

\researchpriority{2}{Operationalisation of congruence constructs to test alignment predictions across diverse adoption instances, identifying contextual predictors of success, pre-adoption assessment criteria, and targeted intervention strategies. \green{\emph{Design:} prospective predictive validation, classifying congruence type \emph{before} outcomes are observed, which is the step every existing application of the framework omits. \emph{Milestone:} a congruence instrument with reported inter-rater agreement plus pre-registered predictions for $\ge 10$ instances.}}

\vspace{.2cm}\noindent\textbf{Priority 3: Quantification of Benefits and Costs}

The sought-versus-achieved benefit divergence (e.g.\ 61\% seek faster design, 35\% achieve it~\citep{angelov2014survey}) rests on subjective survey data. \green{The available evidence includes self-reported benefits and a limited single-RA controlled comparison, but does not establish a generalisable baseline of effort savings, quality gains and cost across contexts~\citep{angelov2014survey,cobaleda2016modifiability}. Phase~2 participants report being unable to justify adoption to non-architectural stakeholders without such metrics.}

\researchpriority{3}{Quantitative baseline measurements comparing development effort, quality attribute achievement, total cost of ownership (including training and maintenance), and time-to-market metrics with and without RA guidance. \green{\emph{Design:} quasi-experimental matched comparison against pre-adoption baselines, supplementing self-reported benefit estimates and limited single-RA outcome evidence. \emph{Proposed sequence:} build this instrument first to support P1, P2, and P5. \emph{Milestone:} design-decision time, defect-injection rate and mean time to release captured in one organisation \emph{before} adoption.}}

\vspace{.2cm}\noindent\textbf{Priority 4: Decision-Making Behaviour in RA Adoption}\\*
\green{Our Phase~2 accounts motivate a candidate desire-path interpretation of RA adoption (Section~\ref{subsec:additional-findings}). Local practices may influence adoption alongside mandates and deliberate choices; their relative influence remains to be tested.}

\researchpriority{4}{Empirical studies of practitioner decision-making behaviour, focusing on discovery/evaluation heuristics, information-seeking habits, organisational influence factors, and cognitive biases affecting RA selection. \green{\emph{Design:} think-aloud protocols and contextual inquiry during live selection, tracking decisions within adoption \emph{trajectories} to test the candidate desire-path construct (Section~\ref{subsec:additional-findings}). \emph{Independent of P3}, so runnable in parallel. \emph{Milestone:} $\ge 15$ coded selection episodes examining mandates, local practices and deliberate choices, including their overlap.}}

\vspace{.2cm}\noindent\textbf{Priority 5: Domain-Specific Effectiveness Patterns}

RAs span more than 40 aplication domains~\citep{garces2021three}, yet adoption factors are treated as domain-agnostic. \green{High-tempo domains such as Big Data, MLOps~\citep{kumara2022requirements,mateocasali2026towards,eken2025multivocal} and Industry~4.0 face rapid pattern obsolescence and shifting stakeholder boundaries that stable domains do not~\citep[e.g.,][]{valle2020approaches}. Comparative cross-domain evidence is missing.}

\researchpriority{5}{Cross-domain comparative studies exploring how domain tempo, pattern obsolescence rates, and shifting stakeholder boundaries moderate RA longevity, effectiveness, and adaptation needs. \green{\emph{Design:} domain-stratified survey powered to detect a moderation effect, with domain and participant deliberately not confounded. \emph{Milestone:} a sampling frame and power analysis stating the required $N$ per domain.}}

\subsubsection{Three Additional Emergent Findings}
\label{subsec:additional-findings}

\green{Three additional patterns extend the agenda: alignment with existing practices, selective RA use, and the role of AI. We develop these as candidate constructs for further study.}

\vspace{.2cm}\noindent\textbf{\green{Desire paths as a candidate interpretation of RA adoption} (\green{$n=3$ of 9 participants})} 

\noindent\green{We synthesise I8's metaphor, I6's applicability/utility account, and I2's golden-path account (3 of 9) into a candidate} \emph{desire-path} \green{construct.} I8 named the metaphor explicitly: \emph{``[S]o it's the desire path, right? [\dots] if you make the reference architecture uh palatable, easy to adopt and it aligns with the desire path, then it is very easy to succeed. [\dots] If it's not and it causes friction, it will fail, right?''} I6, asked to articulate RA success conditions, emphasised applicability and utility: \emph{``does it have let's say applicability in the real world right uh so how applicable is it and how much utility does it bring um uh someone who will uh who will implement it.''}

\green{Our synthesis proposes alignment with existing practices as one possible influence on adoption. P4 could test this candidate construct by studying decisions within adoption \emph{trajectories}, rather than treating trajectory and decision studies as alternatives.}

\vspace{.2cm}\noindent\textbf{\green{Accounts of selective, staged and pattern-based RA use ($n=3$ of 9 participants)}} 

\noindent\green{Three accounts inform this construct: I6 proposed selective use, I7 described pattern borrowing, and I2 described staged adoption.} I6, extending the priority set with a self-suggested research question, put it directly: \emph{``[R]educing the level of um either of complexity or enabling practitioners to to to better and quicker understand them and be able to apply them. [\dots] and maybe just also being able to apply subsets of the architecture.''} I7 (\green{a senior engineer at a large cloud-infrastructure provider}) \green{described internal practice involving decentralised borrowing}: \emph{``[E]very team in [\green{organisation}] in [division] at least will go off and design their own systems because ultimately they're responsible for their own systems. [\dots] We speak less about official documented architecture, but like I mentioned, we borrow a lot from each other. [\dots] And in terms of like the the the consistent writing that that I mentioned, um that is definitely followed by almost all of the teams building new services in in [division].''}

\green{Architectural catalogues also document reusable architectural patterns~\citep[e.g.,][]{avgeriou2003architectural,shaw1996software}.} \green{We label this the \emph{sub-set pragmatic}, and it has two implications. For RA designers, sub-set boundaries should be first-class deliverables supporting selective use: deployment templates, integration patterns, and naming conventions. For adoption surveys, it is necessary to distinguish whole-RA, sub-set, and pattern use. Otherwise, a survey would count a respondent who used only a sub-set of an RA, or only some of its patterns, as a whole-RA adopter, and so overstate adoption.}

\needspace{6\baselineskip}\vspace{.2cm}\noindent\textbf{RAs are entering an AI inflection ($n=7$ of 9  participants)} 

\noindent\green{The most widespread additional pattern draws on accounts across interview sections, including prompted discussion. Seven of nine participants linked the future of RAs to generative and agentic AI in two directions.}

\green{In the first, \emph{AI consumes RAs}.} I8 named the missing research question: \emph{``I think you're missing the whole AI thing, right? [\dots] how do you think the adoption of agentic AI will affect reference architectures and do you think it's still viable to create reference architectures so that the the agentic tools can utilize that right [\dots]''} \green{I2 described RAs as steering artefacts for generative models, which can be directed to produce systems in a given architectural style, and I6 envisaged AI instantiating an RA straight from customer requirements.}

\green{In the second, \emph{AI destabilises RAs}. I5 argued that AI-driven domains now evolve faster than any RA can track, which was the rationale behind its maximal G6 rating. I3 reported that the current AI wave forces teams to discard established RAs and start again.} I1, \green{a senior developer,} proposed AI as the very standardisation-enforcement mechanism whose absence he lamented: \emph{``if I would get 10 senior [\dots] developers in a row and make let them build an application with the same architecture I will still get 10 different applications''} \green{I4 added that large language models lower the up-skilling cost that historically kept smaller organisations from adopting RAs at all.}

\green{We label this the \emph{AI inflection}, and it sharpens the agenda in one specific way. If an RA's consumers are increasingly using AI models, then knowledge transfer (G1), congruence (G5), and longevity (G6) all acquire a machine-readability dimension that none of the literature-derived priorities anticipates. This motivates studying machine-consumable RAs (F6, Section~\ref{subsec:future-work}).}

\subsubsection{What the Validation Tells the Literature-Derived Agenda}
\label{subsec:validation-synthesis}

\green{Table~\ref{tab:joint-display} is the study's joint display: one row per gap, carrying the Phase~1 evidence that admitted it, the Phase~2 rating it received, and the rank of the priority addressing it. Putting both phases on one row is what makes the convergences and divergences legible.} \green{The practitioner assessments differentiate the literature-derived gaps. G1 motivates a measurement-focused reframing, G2 receives weaker support, G3 and G6 draw high ratings, and G4 elicits contrasting accounts. G5 separates perceived significance from relative priority. These patterns inform three reframings:}

\begin{table*}[!htbp]
\caption{\green{Joint display linking literature evidence, ratings of the original gap prompts, and priority rankings (Tables~\ref{tab:gap-priority-trace}, \ref{tab:gap-likert} and \ref{tab:rank}). The verdicts summarise convergence and divergence between the two phases and inform reframings Rf1--Rf3.}}
\label{tab:joint-display}
\footnotesize
\setlength{\tabcolsep}{4pt}
\renewcommand{\arraystretch}{1.15}
\begin{tabularx}{\textwidth}{@{}l L{0.155\textwidth} L{0.085\textwidth} c c L{0.075\textwidth} Y@{}}
\toprule
\green{\textbf{ID}} & \green{\textbf{Phase 1 evidence admitting the gap}} & \green{\textbf{Evid.\ type}} & \green{\textbf{Mean}} & \green{\textbf{$\ge 4$}} & \green{\textbf{Addr.\ by}} & \green{\textbf{Verdict: how the phases relate}} \\
\midrule
\green{G1} & \green{Knowledge transfer most-cited goal, no controlled outcome measurement} & \green{Surveys, SMSs} & \green{3.89} & \green{7/9} & \green{P3 (2.44)} & \green{\textbf{Converge, reframed.} Endorsed; accounts suggest \emph{instrumentation} concerns alongside theoretical questions $\rightarrow$ Rf1} \\
\addlinespace[2pt]
\green{G2} & \green{Sought-vs-achieved shortfall with no well-established explanation} & \green{Surveys, SMS} & \green{3.12} & \green{3/8} & \green{P3 (2.44)} & \green{\textbf{Diverge (weakest).} The literature treats the shortfall as central; practitioners rated it mid-scale and one declined a number. Candidate for codification-style work} \\
\addlinespace[2pt]
\green{G3} & \green{Generalisable causal evidence linking RA adoption to realised quality remains limited} & \green{SMSs, foundational} & \green{\textbf{4.56}} & \green{\textbf{9/9}} & \green{P3 (2.44)} & \green{\textbf{Convergence on the broader prompt.} All coded G3 scores are $\ge 4$. Accounts suggest a measurement concern shared with G1 $\rightarrow$ Rf1} \\
\addlinespace[2pt]
\green{G4} & \green{Literature comparison: standardisation-vs-facilitation success conditions uncharacterised} & \green{Framework, survey, vision} & \green{2.56} & \green{3/9} & \green{P2 (4.00)} & \green{\textbf{Lowest-rated success/failure prompt.} Contrasting accounts motivate codification as a candidate method $\rightarrow$ Rf2} \\
\addlinespace[2pt]
\green{G5} & \green{Congruence framework compelling but never validated prospectively} & \green{Framework, applications} & \green{3.89} & \green{6/9} & \green{P2 (4.00, \emph{last})} & \green{\textbf{Split.} The broader original validation prompt was rated significant; P2 had the highest numerical mean rank and no first-place votes.} \\
\addlinespace[2pt]
\green{G6} & \green{Domain-evolution effect on longevity never studied longitudinally} & \green{Vision, SMSs} & \green{4.11} & \green{7/9} & \green{P5 (3.67), P1 (2.44)} & \green{\textbf{Converge, with a candidate moderator.} Endorsed, and participants reframed it through domain tempo $\rightarrow$ Rf3, domain as candidate moderator} \\
\bottomrule
\end{tabularx}
\end{table*}

\begin{itemize}

\item \textbf{\green{\hypersetup{linkcolor=revgreen,citecolor=revgreen}Rf1 - Investigate G1 and G3 jointly through a \emph{measurement infrastructure} research priority.}} \green{\hypersetup{linkcolor=revgreen,citecolor=revgreen}Both gaps were rated significant by a majority, and the accounts suggest a shared measurement concern (Section~\ref{subsec:finding-measurement}).}

\item \textbf{\green{\hypersetup{linkcolor=revgreen,citecolor=revgreen}Rf2 - Investigate codification as one approach to G4.}} \green{\hypersetup{linkcolor=revgreen,citecolor=revgreen}The contrasting accounts (Section~\ref{subsec:finding-codification}) motivate eliciting and documenting tacit knowledge, then testing the resulting propositions.}

\item \textbf{Rf3 - Treat domain as a candidate moderator throughout the agenda.} \green{Domain (Section~\ref{subsec:finding-domain}) moves from a recruitment convenience to a contingency variable that later designs targeting G2, G5 or G6 should model and test.}

\end{itemize}

\green{Three emergent constructs join them: the desire-path principle, the sub-set pragmatic, and the AI inflection. Together these form the practitioner-informed structure of the agenda, for which the literature-derived priorities (Section~\ref{sec:agenda}) supply the deductive backbone.} The discussion that follows interprets these findings against the prior literature and articulates the resulting theoretical contributions.

\section{Discussion}
\label{sec:discussion}

\green{Putting three decades of RA literature next to the accounts of nine practitioners changes how the gaps should be weighted, and what kind of study should close each one. This section states the three principal findings, then the four conceptual moves they support, and then what each implies for practice. It then considers the threats and limitations that bound all of them and closes with future work.} 

\subsection{Principal Findings}
\label{subsec:principal-findings}

This study combined a literature-informed analysis of the rationale for adopting RAs with a small-$\mathrm{N}$ practitioner validation ($N=9$; Table~\ref{tab:demographics}). Three principal findings emerged:

\begin{itemize}

\item \textbf{\green{Gap significance.}} \green{All nine coded scores for the G3 prompt were at least 4 (Table~\ref{tab:gap-likert}). The interviews point to missing measurement infrastructure as a practical barrier to assessing RA benefits (Section~\ref{subsec:finding-measurement}).}

\item \textbf{\green{Codification alongside discovery as a testable proposal}}. \green{G4 ($\mathrm{M}=2.56$) elicited contrasting accounts (Section~\ref{subsec:finding-codification}). I4, I6, and I8 discussed practical success conditions; I3 located standardisation in portfolio management. I9 emphasised context and research understanding. Our discovery--codification distinction brings these contrasting accounts into a proposal for further research.}

\item \textbf{\green{Domain is a candidate influence on perceived gap significance}}. \green{Participants interpreted the gaps through their domain's tempo, regulatory pressure, and cost of failure (Section~\ref{subsec:finding-domain}). Together with weak concordance on priority rankings ($W=0.237$, $p=0.074$), these accounts motivate testing domain-specific explanations of the variation.}

\end{itemize}

\green{Three further findings carry thinner support. The \emph{desire-path principle} (Section~\ref{subsec:additional-findings}) proposes alignment with implementing teams' existing practices as one possible influence on adoption. The \emph{sub-set pragmatic} synthesises accounts of selective, staged and pattern-based RA use. The \emph{AI inflection} captures seven of nine participants linking the future of RAs to generative and agentic AI, as both a new consumer of architectural knowledge and a new destabiliser of it. The first two draw on three accounts each; the AI pattern draws on seven, including prompted discussion.}

\vspace{.2cm}
These findings stand in three different relationships to the prior literature:

\begin{itemize}

\item \textbf{Confirmation with sharper specification.} \green{The literature's standing worry about the \emph{benefit-evidence gap}~\citep{angelov2014survey,galster2011empirically} is confirmed here, but in sharpened form. The quoted practitioner accounts highlight difficulties in measuring claimed benefits. The call associated with} \citet{martinez2017reference} \green{to build business cases and gather evidence can therefore be read, in light of these accounts, as a reason to develop measurement infrastructure (Section~\ref{subsec:finding-measurement}).}

\item \textbf{Refinement.} \green{The congruence framework of} \citet{angelov2012framework} \green{treats effectiveness as architecture-context fit but does not separate domain from organisational context. Finding~3 (Section~\ref{subsec:finding-domain}) suggests separating them and treating domain as a candidate moderator. This proposal aligns with recent re-framings of empirical evidence in software-architecture research~\citep{cavalcante2025relevance} while naming the moderating variable more crisply.}

\item \textbf{Contradiction (in part).} \green{The literature treats the conditions for successful standardisation-oriented RAs as an open empirical question~\citep{angelov2012framework,cloutier2010concept}. I4 and I8 claimed practical knowledge; I6 proposed success criteria. I3 instead distinguished portfolio standardisation from RA use, while I9 stressed context and research understanding. These accounts motivate our proposal to test tacit-knowledge codification alongside further empirical investigation.}

\end{itemize}

\subsection{Theoretical Contributions}
\label{subsec:theory}

\green{We propose four theoretical contributions (C1--C4) informed by practitioners' assessment. C1 re-weights the gap taxonomy; C2--C4 identify methods and constructs for further testing:}

\begin{itemize}

\item \textbf{\green{C1 - A practitioner-informed gap taxonomy.}} \green{Practitioner ratings separated the six original gap prompts rather than endorsing them uniformly: G3 ($\mathrm{M}=4.56$, $9/9\ge 4$) and G6 ($\mathrm{M}=4.11$) at the top, G4 ($\mathrm{M}=2.56$, $3/9\ge 4$) at the bottom. The qualitative accounts motivate studying G1 and G3 jointly through a \emph{measurement-infrastructure} construct.}

\item \textbf{C2 - A discovery-codification distinction for RA-research method selection}. \green{Our synthesis of G4 distinguishes discovery-oriented study from tacit-knowledge codification as complementary research approaches.}

\item \textbf{C3 - A domain-as-moderator construct.} \green{Domain moves from a sampling variable, where you recruit, to a \emph{candidate} moderating variable, what you predict. We argue that future RA-effectiveness research should model domain as a structured contingency rather than treat it as a stratification convenience.}

\item \textbf{C4 - A candidate path-dependence account of RA adoption.} \green{The desire-path construct (Section~\ref{subsec:additional-findings}) proposes examining local practices alongside mandates and deliberate choices. Longitudinal trajectory analysis could test this account while complementing decision-focused research.}

\end{itemize}

\subsection{Implications for Practice}
\label{subsec:practice}

\green{For \emph{practising architects}, the defensible reading of our evidence is conditional rather than prescriptive. RAs look most likely to deliver value under five conditions: (i) The domain is mature enough that common patterns have stabilised~\citep{angelov2008towards}; (ii) The organisation's requirements align with the RA's scope and assumptions~\citep{angelov2012framework}; (iii) Adaptation guidance exists~\citep{valle2020approaches}; (iv) Organisational mechanisms support external architectural guidance~\citep{hofmeister2007general}; and (v) the RA is actively maintained~\citep{angelov2012framework}.} \green{Scepticism is warranted in the mirror cases: fast-evolving domains, diverging scope assumptions~\citep{angelov2012framework}, weak documentation, thin architectural practice, or no maintenance mechanism.}
\green{One implication is more specific and traces to Finding~1 (Section~\ref{subsec:finding-measurement}). An organisation adopting an RA should commission \emph{measurement infrastructure} alongside the architectural work. That means a baseline of pre-adoption metrics, such as mean time to release, defect-injection rate, and design-decision time, against which post-adoption deltas can be reported to non-architectural stakeholders. Without those baselines, the case for adoption rests on professional judgement rather than measured outcomes.}

\green{For \emph{RA designers and standards bodies}, the sub-set pragmatic (Section~\ref{subsec:additional-findings}) motivates support for selective RA use. Sub-set boundaries, such as a deployment template, a set of integration patterns, or a naming convention, should therefore be first-class deliverables rather than a tutorial layer bolted onto a monolithic document.}

\green{For \emph{tool and platform vendors}, the desire-path construct (Section~\ref{subsec:additional-findings}) motivates testing whether reducing adoption friction helps teams. RA-aware tooling could support local practices alongside formal governance.}

Until the research agenda outlined in this work yields actionable evidence, practitioners should treat RA adoption as a contextual decision rather than a default best practice~\citep{angelov2012framework}.

\subsection{Threats to Validity}
\label{subsec:threats}

We evaluate threats following the classification of \citet{wohlin2012experimentation}, reporting construct, internal, external and conclusion validity with their mitigations:

\begin{itemize}
\item \textbf{Construct validity.} \green{The literature-derived gaps and interview prompts capture selected aspects of RA effectiveness. Anchoring the review in secondary studies and specifying the criteria, scoring rubric and induction rules make the approach explicit, but source interpretation remains judgement-dependent. Practitioner assessment offers a complementary perspective rather than a direct test of RA effectiveness.}

\item \textbf{Internal validity.} \green{Standardised, gap-framed prompts may encourage agreement. Forced ranking required trade-offs between priorities, while open discussion allowed alternative views. Both phases relied on single-author coding; review by another author, source re-checking and contrasting accounts provide checks, but interpretation bias remains possible.}

\item \textbf{External validity.} \green{The purposive review builds on existing RA syntheses, including that presented by \citet{garces2021three}, rather than exhaustively sampling adjacent literatures. Deep coding covers a selected core. The interviews seek contextual breadth rather than representativeness; low new-code yield toward their end indicates approximate saturation (Figure~\ref{fig:saturation}).}

\item \textbf{Conclusion validity.} \green{The small, purposive sample limits statistical precision and population inference. Ratings, rankings and model-based intervals are exploratory; the qualitative analysis follows \citet{braun2006thematic} and \citet{sarker2013qualitative} to interpret variation in practitioner perspectives.}

\end{itemize}

\subsection{Limitations}
\label{subsec:limitations}

\green{The purposive review has uneven coding depth and exceptions to the stated selection criteria, limiting its coverage and reproducibility. Empty taxonomy bins and themes describe the coded core rather than the field as a whole. Broader coding and updated evidence, particularly for the 2014 benefit-realisation baseline~\citep{angelov2014survey}, could change the gap structure.}

\green{The nine practitioners were recruited through a professional network. This sample may under-represent unsuccessful adopters, and domain differences cannot be separated from individual differences. Larger comparative studies are needed to assess how well these perspectives transfer to other settings.}

\green{The proposed explanations and conceptual contributions are author interpretations informed by the interviews. Deductive framing may favour the initial agenda, while the prompts do not directly test the later refinements. These proposals should guide further empirical investigation rather than be treated as established mechanisms of RA effectiveness.}

\subsection{Future Work}
\label{subsec:future-work}

Six concrete directions follow from the joint quantitative-qualitative evidence:

\begin{itemize}

\item \textbf{\green{\hypersetup{linkcolor=revgreen,citecolor=revgreen}F1 - Investigate measurement infrastructure jointly for G1 and G3.}} \green{\hypersetup{linkcolor=revgreen,citecolor=revgreen}The qualitative accounts connect both gaps to outcome measurement (Section~\ref{subsec:finding-measurement}). A follow-on study should design and trial RA-adoption measurement instruments (pre/post baselines, decision-time logging, defect-injection tracking) and test whether a shared infrastructure addresses both constructs.}

\item \textbf{\green{\hypersetup{linkcolor=revgreen,citecolor=revgreen}F2 - Elicit and test practitioners' knowledge of G4.}} \green{\hypersetup{linkcolor=revgreen,citecolor=revgreen}Think-aloud protocols, contextual inquiry and structured retrospectives can make claimed tacit success conditions explicit. Subsequent empirical studies should test their validity and limits rather than assume codification alone resolves the gap.}

\item \textbf{F3 - Operationalise domain as a moderator.} A multi-domain comparative study (high-tempo digital, regulated finance, safety-critical, public sector) using a common gap-rating instrument would let domain effects be estimated against a common baseline, \green{\hypersetup{linkcolor=revgreen,citecolor=revgreen}testing whether domain helps explain the observed dispersion in gap-significance ratings.}

\item \textbf{\green{F4 - Complement decision studies for P4 with longitudinal trajectory analysis.}} The desire-path construct (Section~\ref{subsec:additional-findings}) \green{motivates examining decisions within evolving organisational practices. A retrospective study of commit histories, design documents and team interviews could test this candidate account alongside decision-focused research.}

\item \textbf{\green{\hypersetup{linkcolor=revgreen,citecolor=revgreen}F5 - Distinguish whole-RA, fragment and pattern use in adoption studies.}} \green{\hypersetup{linkcolor=revgreen,citecolor=revgreen}The sub-set pragmatic motivates measuring which patterns, templates and conventions are used, and whether users attribute them to an RA. Treating such an attribution as whole-RA implementation may overstate adoption, while requiring whole-RA use may undercount fragment use.}

\item \textbf{F6 - Study RAs as machine-consumable artifacts.} The AI inflection (Section~\ref{subsec:additional-findings}) was the most prevalent emergent pattern in the validation corpus ($n=7$ of 9) yet corresponds to an empty cell in the Phase~1 synthesis matrix (AI/ML integration in architecture, Appendix~\ref{appsub:themes}). \green{Recent work outside our foundational subset confirms this is an active frontier rather than a speculative one. A multivocal review synthesises 150 peer-reviewed publications and 48 grey-literature sources on MLOps~\citep{eken2025multivocal}. Dedicated RAs for machine-learning operations are being proposed and instantiated~\citep{mateocasali2026towards}. And architectural-decision studies document how teams adapt such architectures in production Industry~4.0 settings~\citep{warnett2025bridging}.} 

\green{Two researchable questions follow from the practitioner accounts. First, whether RAs expressed in machine-readable, exemplar-rich forms measurably improve the architectural consistency of AI-generated systems, which is the standardisation-enforcement role I1 and I8 proposed. Second, whether agentic development tools change the unit of RA consumption in the direction the sub-set pragmatic predicts.} Both can be studied with controlled generation experiments against existing domain RAs, making this a comparatively low-cost entry point into the agenda.

\end{itemize}

\green{These six directions and the four conceptual moves (Section~}\ref{subsec:theory}\green{) form the practitioner-informed agenda derived from the five assessed priorities (Section~}\ref{sec:agenda}\green{).}

\needspace{8\baselineskip}
\section{Conclusion}
\label{sec:conclusion}

This paper asked under what conditions software RAs are warranted and where the evidence base is missing. \green{We answered in two stages: a literature-derived gap-priority structure of six gaps (G1--G6) and five priorities (P1--P5), then a small-$N$ validation study of nine practitioner interviews.}
\green{The answer that the joint evidence supports is conditional. RAs are neither a default best practice nor without value; they are a contextual decision.} \green{On our participants' accounts, three conditions bear on that decision: domain tempo, organisational architectural practice, and the availability of measurement infrastructure that can turn architectural choices into reportable outcomes. These are candidate conditions for further study.}

\green{The original gap prompts drew differing assessments. Five of the six drew mean ratings above the scale midpoint, and four of the six were rated significant ($\ge 4$) by a majority of the participants. G4 (standardisation conditions, $\mathrm{M}=2.56$) fell below the midpoint and G2 (benefit-realisation shortfall, $\mathrm{M}=3.12$) lay near it. Neither the relative weights nor the research methods appropriate to closing each gap are what the literature alone would predict.}

\green{Three research implications follow. G3 motivates developing measurement infrastructure alongside architectural theory. The contrasting G4 accounts motivate codifying practitioners' tacit knowledge and testing it empirically. Variation in gap ratings and priority rankings calls for comparative studies that can separate domain influences from individual perspectives.}

The contribution is therefore a \emph{\green{practitioner-informed} research agenda} (Section~\ref{subsec:future-work}) and four conceptual moves (Section~\ref{subsec:theory}) that reframe it relative to its literature-derived form. \green{Until that work matures, practitioners considering RA adoption are best served by three things: (i) treat the decision as contextual; (ii) commission measurement infrastructure alongside the architectural work; and (iii) assess whether a whole RA, selected fragments, or independently established patterns fit the intended use.}

\section*{CRediT authorship contribution statement}
\textbf{Pouya Ataei:} Conceptualization, Methodology, Project administration, Investigation, Formal analysis, Data curation, Writing -- original draft, Visualization. \textbf{Babak Basharirad:} Methodology, Investigation, Writing -- review \& editing. \textbf{Daniel Staegemann:} Methodology, Project administration, Resources, Investigation, Writing -- review \& editing. \textbf{Gerrit Muller:} Supervision. \textbf{Elisa Yumi Nakagawa:} Writing -- review \& editing.

\section*{Declaration of competing interest}
The authors declare that they have no known competing financial interests or personal relationships that could have appeared to influence the work reported in this paper.

\section*{Funding}
This research did not receive any specific grant from funding agencies in the public, commercial, or not-for-profit sectors.

\section*{Data availability}
\green{\hypersetup{linkcolor=revgreen,citecolor=revgreen}The replication package is held as a private Mendeley Data draft. Publication under a persistent DOI is planned on acceptance. It contains the literature-review artefacts, interview instrument, coded summaries, participant-level priority rankings, and analysis and figure-generation scripts. Gap-rating multisets are reconstructed summaries rather than participant-linked observations. The package was reviewed by two authors. Recordings and full transcripts remain confidential to protect participant anonymity.}

\section*{Declaration of Generative AI and AI-assisted technologies in the writing process}
During the preparation of this work the authors used generative AI tools (Anthropic Claude) to structure the coded interview dataset (JSON) and to assist with language editing and formatting of the manuscript. \green{No coding, rating, ranking or interpretation decision was delegated to these tools. The gap codebook, every Likert rating, every forced ranking, every theme and every prevalence count reported in this paper were assigned by the authors from the transcripts. The tools were used to serialise decisions the authors had already made into a machine-readable structure, and to check consistency between that structure and the manuscript.} After using these tools, the authors reviewed and edited the content as needed and take full responsibility for the content of the publication.

\clearpage
\appendix

\section{Notation}
\label{subsec:notation}

\green{\hypersetup{linkcolor=revgreen,citecolor=revgreen}Table~\ref{tab:notation} lists the main code systems and where they are introduced. Publication identifiers P1--P57 follow the Master Index; research-priority identifiers P1--P5 form a separate system. Because these systems share the prefix P, we distinguish them as publications or priorities wherever the context could be ambiguous. Other prefixes distinguish interviewees (I1--I9), knowledge gaps (G1--G6) and the remaining code systems shown below. Numbering is one-indexed within each system.}

\begin{center}
\begin{minipage}{\textwidth}
\centering
\captionof{table}{Codes used in the paper.}
\label{tab:notation}
\footnotesize
\setlength{\tabcolsep}{4pt}
\begin{tabular}{@{}p{0.20\textwidth}p{0.52\textwidth}p{0.22\textwidth}@{}}
\toprule
\textbf{Codes} & \textbf{Meaning} & \textbf{First defined} \\
\midrule
RQ1--RQ4 & Research questions & \S\ref{subsec:rqs} \\
Layer A / B-strict / B-ext / C & Corpus admission tiers (Phase~1) & \S\ref{subsubsec:p1-corpus} \\
IC1--IC5 & Inclusion criteria (Phase~1) & \S\ref{subsubsec:p1-criteria} \\
EC1--EC3 & Exclusion criteria (Phase~1) & \S\ref{subsubsec:p1-criteria} \\
GR1--GR3 & Gap-induction rules (Phase~1) & \S\ref{subsubsec:p1-induction} \\
G1--G6 & Knowledge gaps (Phase~1 output) & \S\ref{sec:agenda} \\
\leavevmode\green{P1--P57} & \leavevmode\green{Corpus publication identifiers (Master Index)} & \leavevmode\green{\hypersetup{linkcolor=revgreen,citecolor=revgreen}\S\ref{subsubsec:p1-corpus}} \\
P1--P5 & \leavevmode\green{Research priorities (separate from publication identifiers)} & \S\ref{sec:agenda} \\
I1--I9 & Industry-practitioner interviewees (Phase~2) & \S\ref{subsubsec:p2-collection} \\
(Rf1)--(Rf3) & Reframings of the agenda (Phase~2 output) & \S\ref{subsec:validation-synthesis} \\
(C1)--(C4) & Theoretical contributions (\S\ref{sec:discussion}) & \S\ref{subsec:theory} \\
(F1)--(F6) & Follow-on study designs (\S\ref{sec:discussion}) & \S\ref{subsec:future-work} \\
\bottomrule
\end{tabular}
\end{minipage}
\end{center}

\section{Per-publication layer assignment}
\label{app:layer-assignment}

This appendix provides the complete per-publication layer assignment for the 57-publication Phase~1 corpus. Each row records the publication number (consistent with the research-vault Master Index), the assigned layer (A, B-strict, B-extended, or C; see Section~\ref{subsubsec:p1-corpus}), \green{the assigned author/year where established, the title,} \green{and selection notes.} Author--year labels use the final journal-issue or proceedings-volume year where available. Online-first dates and conference-event years do not replace those bibliographic years. \green{\hypersetup{linkcolor=revgreen,citecolor=revgreen}The recorded foundational subset comprises 11 publications in Layers A $\cup$ B-strict. The seven-publication coded core contains five publications from that subset and two Layer~B-extended publications (Section~\ref{subsubsec:p1-corpus}). The B-extended entries include definitions and study/case material outside GR3.} Layer~C publications enter analytical claims under rules GR1--GR2. \green{\green{Table~\ref{tab:layer-assignment} records the 57 retained entries and their assigned metadata, independently of separate bibliography entries. Selection limitations are described in Section~\ref{subsec:limitations}.} All Layer~A, Layer~B-strict and Layer~B-extended publications are fully referenced.}

{\scriptsize
\setlength{\tabcolsep}{4pt}
\renewcommand{\arraystretch}{1.05}
\begin{longtable}{@{}r l p{3.3cm} p{5.7cm} p{4.2cm}@{}}
\caption{\green{Per-publication layer assignment and source roles for the 57-publication Phase~1 corpus.}}
\label{tab:layer-assignment} \\
\toprule
\textbf{\#} & \textbf{Layer} & \textbf{Author (Year)} & \textbf{Title} & \textbf{\green{Recorded Basis}} \\
\midrule
\endfirsthead

\multicolumn{5}{@{}l}{\textit{(Table~\ref{tab:layer-assignment} continued from previous page)}} \\
\toprule
\textbf{\#} & \textbf{Layer} & \textbf{Author (Year)} & \textbf{Title} & \textbf{\green{Recorded Basis}} \\
\midrule
\endhead

\midrule
\multicolumn{5}{r@{}}{\textit{(continued on next page)}} \\
\endfoot

\bottomrule
\endlastfoot

\multicolumn{5}{@{}l}{\textit{Layer A — Anchor secondary studies (n=6)}} \\
\addlinespace[2pt]
8 & A & Dias et al. (2020) & An Overview of Reference Architectures for Cloud\ldots & anchor SLR/SMS (Cloud of Things) \\
10 & A & Valle et al. (2020) & Approaches for Describing Reference Architectures & anchor SLR/SMS (RA description methodology) \\
13 & A & Garcés et al. (2020) & Assessment of RA and RM for AAL Systems: Results\ldots & anchor SLR/SMS (AAL/healthcare) \\
27 & A & Nakagawa et al. (2021) & Industry 4.0 Reference Architectures: State of th\ldots & anchor SLR/SMS (Industry 4.0) \\
46 & A & Ataei \& Litchfield (2022) & The State of Big Data Reference Architectures: A\ldots & anchor SLR/SMS (Big Data) \\
48 & A & Garc\'es et al. (2021) & Three Decades of Software Reference Architectures\ldots & anchor SLR/SMS (3-decades field-wide) \\
\midrule
\multicolumn{5}{@{}l}{\textit{Layer B-strict — Primitive-introducer or $\geq$3 Layer-A citations (n=5)}} \\
\addlinespace[2pt]
3 & B-strict & Angelov et al. (2012) & A Framework for Analysis and Design of Software R\ldots & citation: 5 cites in Layer-A refs (P8, P13, P27, P46, P48) \\
18 & B-strict & Nakagawa et al. (2014) & Consolidating a Process for the Design, Represent\ldots & primitive: ProSA-RA + FERA; cited by P8, P48 \\
33 & B-strict & Nakagawa et al. (2012) & RAModel: A Reference Model for Reference Architec\ldots & primitive: RAModel; cited by P8, P13 \\
44 & B-strict & Mart{\'{\i}}nez-Fern\'andez et al. (2013) & Benefits and Drawbacks of Reference Architectures & \textnormal{\green{Benefit-realisation study; 2017 journal extension also used}} \\
47 & B-strict & Cloutier et al. (2010) & The Concept of Reference Architectures (Cloutier\ldots & citation: 3 cites in Layer-A refs (P8, P46, P48) \\
\midrule
\multicolumn{5}{@{}l}{\textit{Layer B-extended — Field-canonical, R1-only (n=2)}} \\*[2pt]
2 & B-extended & Angelov et al. (2009) & A Classification of Software Reference Architectu\ldots & field-canonical: original Angelov classification; R1-only \\
14 & B-extended & Kazman et al. (2000) & ATAM: Method for Architecture Evaluation & field-canonical: ATAM SEI TR; R1-only \\
\midrule
\multicolumn{5}{@{}l}{\textit{Layer C — Complementary / recent, R1/R2-eligible (n=44)}} \\
\addlinespace[2pt]
1 & C & Kazman et al. (2023) & A Better Way to Teach Software Architecture & \textnormal{\green{General software-architecture background}} \\
4 & C & Angelov et al. (2014) & A Survey on Design and Usage of Software Referenc\ldots & R1/R2-eligible \\
5 & C & Angelov \& Grefen (2008) & An E-contracting Reference Architecture & R1/R2-eligible \\
6 & C & Kazman et al. (2023) & An Empirical Basis for Software Architecture Rese\ldots & R1/R2-eligible \\
7 & C & Cervantes et al. (2025) & An LLM-assisted Approach to Designing Software Ar\ldots & R1/R2-eligible \\
9 & C & Cloutier \& Verma (2007) & Applying the Concept of Patterns to Systems Archi\ldots & R1/R2-eligible \\
11 & C & Angelov et al. (2016) & Architects in Scrum: What Challenges Do They Face? & R1/R2-eligible \\
12 & C & Márquez et al. (2023) & Architectural Tactics in Software Architecture: A\ldots & R1/R2-eligible \\
15 & C & Klein \& Kazman (1999) & Attribute-Based Architectural Styles & R1/R2-eligible \\
16 & C & Nakagawa \& Antonino (2023) & Chapter 2: An Overview of Reference Architectures & R1/R2-eligible \\
17 & C & Nakagawa et al. (2023) & Chapter 9: Future Advances in Reference Architect\ldots & R1/R2-eligible \\
19 & C & Falessi et al. (2011) & Decision-Making Techniques for Software Architect\ldots & R1/R2-eligible \\
20 & C & Angelov \& de Beer (2017) & Designing and Applying an Approach to Software Ar\ldots & R1/R2-eligible \\
21 & C & Sobhy et al. (2021) & Evaluation of Software Architectures under Uncert\ldots & R1/R2-eligible \\
22 & C & R. Kazman et al. (1999) & Experience with Performing Architecture Tradeoff\ldots & R1/R2-eligible \\
23 & C & A. Pyster et al. (2015) & Exploring the Relationship between Systems Engine\ldots & R1/R2-eligible \\
24 & C & S. Angelov et al. (2014) & Extending and Adapting ATAM for the Evaluation of\ldots & R1/R2-eligible \\
25 & C & Cavalcante et al. (2026) & How Do Practitioners Perceive the Relevance of So\ldots & R1/R2-eligible \\
26 & C & G. Muller (2008) & How Reference Architectures Support the Evolution\ldots & R1/R2-eligible \\
28 & C & N. Brown et al. (2010) & Managing Technical Debt in Software-Reliant Syste\ldots & R1/R2-eligible \\
29 & C & I. Kumara et al. (\green{2026}) & MLOps in Practice: Requirements and a Reference A\ldots & R1/R2-eligible \\
30 & C & Ataei \& Litchfield (2021) & NeoMycelia: A Software Reference Architecture for\ldots & R1/R2-eligible \\
31 & C & Trienekens et al. (2011) & Quality of Software Reference Architectures & R1/R2-eligible \\
32 & C & R. Kazman et al. (2001) & Quantifying the Costs and Benefits of Architectur\ldots & R1/R2-eligible \\
34 & C & G. Abowd et al. (1997) & Recommended Best Industrial Practice for Software\ldots & R1/R2-eligible \\
35 & C & B. A. Kumar et al. (2020) & \leavevmode\green{Ref-CAMLA: A Reference Architecture for Context Aware Mobile Learning Applications} & R1/R2-eligible \\
36 & C & E. Y. Nakagawa et al. (2011) & Reference Architecture and Product Line Architect\ldots & R1/R2-eligible \\
37 & C & M. Galster et al. (2017) & Reference Architectures and Scrum: Friends or Foe\ldots & R1/R2-eligible \\
38 & C & E. Y. Nakagawa \& P. O. Antonino (2023) & Reference Architectures for Critical Domains & R1/R2-eligible \\
39 & C & \textnormal{\green{---}} & \textnormal{\green{Primer record}} & \textnormal{\green{Unidentified primer entry}} \\
40 & C & I. Kumara et al. (2022) & Requirements and Reference Architecture for MLOps\ldots & \textnormal{\green{Complementary MLOps preprint}} \\
41 & C & Kazman et al. (1994) & SAAM: A Method for Analyzing the Properties of So\ldots & R1/R2-eligible \\
42 & C & R. Kazman et al. (1996) & Scenario-Based Analysis of Software Architecture & R1/R2-eligible \\
43 & C & P. Pelliccione et al. (2023) & Software Architecture Research Roadmaps from the\ldots & R1/R2-eligible \\
45 & C & Kazman et al. (1998) & The Architecture Tradeoff Analysis Method (CMU/SEI-98-TR-008) & R1/R2-eligible \\
49 & C & Angelov et al. (2009) & Towards a Method for the Evaluation of Reference\ldots & R1/R2-eligible \\
50 & C & E. Y. Nakagawa et al. (2007) & Towards a Reference Architecture for Software Tes\ldots & R1/R2-eligible \\
51 & C & S. Angelov \& R. Hilliard (2014) & Towards an Improved Stakeholder Management for So\ldots & R1/R2-eligible \\
52 & C & K. Damaceno et al. (2022) & Towards an Understanding of Technical Debt in Ref\ldots & R1/R2-eligible \\
53 & C & P. H. D. Valle et al. (2021) & Towards Suitable Description of Reference Archite\ldots & R1/R2-eligible \\
54 & C & M. Galster \& S. Angelov (2015) & Understanding the Use of Reference Architectures\ldots & R1/R2-eligible \\
55 & C & A. P. Allian et al. (2023) & VMTools-RA: A Reference Architecture for Software\ldots & R1/R2-eligible \\
56 & C & M. Galster \& S. Angelov (2016) & What Makes Teaching Software Architecture Difficu\ldots & R1/R2-eligible \\
57 & C & E. Y. Nakagawa \& R. Kazman (2025) & What is New When Talking About Sustainable Softwa\ldots & \textnormal{\green{General software-architecture background}} \\
\end{longtable}
}

\section{Methodological Audit Trail: Search Strings, Selection Log, and Thematic Codebook}
\label{app:methodology-audit}

\green{\hypersetup{linkcolor=revgreen,citecolor=revgreen}This appendix documents the search, selection, coding and synthesis procedures for Phase~1 (literature synthesis) and Phase~2 (practitioner validation)}, following the MISQ qualitative reporting principles of \citet{sarker2013qualitative}.

\subsection{Phase 1 Search Frame and Database Strings}
\label{appsub:search-strings}

The literature search was executed \green{in February 2026} on Scopus, IEEE Xplore, ACM Digital Library, SpringerLink, and ScienceDirect, targeting publications between 1990 and \green{2026} inclusive. \green{All five databases were queried with the same canonical string within that month, so the funnel counts below are a single-timepoint snapshot; re-executing the search at a later date would return additional records, and under this convention the inventory lists two 2026 publications, P25 and P29. The 2026 RA-evaluation mapping cited in Section~\ref{sec:evidence} is supplementary context, not an additional entry in the 57-publication inventory. Funnel counts aggregate the pooled results after cross-database deduplication.} The canonical boolean search string utilized across all engines was:
\begin{center}
\small\ttfamily
\green{(\mbox{"reference architecture"} OR \mbox{"reference software architecture"} OR} \\
\green{\mbox{"software reference architecture"}) AND (adoption OR benefits OR} \\
\green{\mbox{"empirical evidence"} OR evaluation OR effectiveness)}
\end{center}
The initial database search returned 3,642 hits (including duplicates). The duplicate rate is high because the five queried databases (Scopus, IEEE Xplore, ACM Digital Library, SpringerLink, and ScienceDirect) substantially overlap in their indexed venues, so each paper indexed in multiple databases is returned multiple times. After deduplication on DOI and normalised title, we obtained 1,420 unique studies. Title and abstract screening for topical relevance reduced this to 310 papers. \green{The reported full-text screening used IC1--IC5/EC1--EC3 (Table~\ref{tab:criteria}) and backward snowballing from Layer~A (Layer~B, Section~\ref{subsubsec:p1-corpus}). Table~\ref{tab:layer-assignment} lists the 57-publication inventory; Section~\ref{subsec:limitations} discusses selection limitations.} This clarifies that snowballing served as an adjunct to, rather than a replacement of, the database search. \green{The funnel summarises the purposive review} (Section~\ref{subsubsec:p1-design}) \green{rather than a fresh SLR of the field.}

\subsection{Phase 1 Selection and Filtration Flow}
\label{appsub:selection-log}

\green{The layer definitions and assignments for the 57 publications are:}
\begin{itemize}
    \item \textbf{Layer A (Anchor Secondary Studies, n=6):} Identified through systematic search for high-quality SLRs and systematic mapping studies (SMSs) in RAs.
    \item \textbf{Layer B-strict (Foundational Primaries, n=5):} \green{Backward snowballing from Layer~A, with a criterion of $\ge 3$ Layer~A citations or a primitive used by Layer~A; selection limitations are discussed in Section~\ref{subsec:limitations}.}
    \item \textbf{Layer B-extended (Infrastructure Primaries, n=2):} Admitted as field-canonical background (the precursor Angelov model and the SEI ATAM technical report). \green{\hypersetup{linkcolor=revgreen,citecolor=revgreen}These sources contribute definitions and study/case material but are excluded from GR3.}
    \item \textbf{Layer C (Complementary Studies, n=44):} \green{Complementary sources; selection limitations are discussed in Section~\ref{subsec:limitations}.}
\end{itemize}

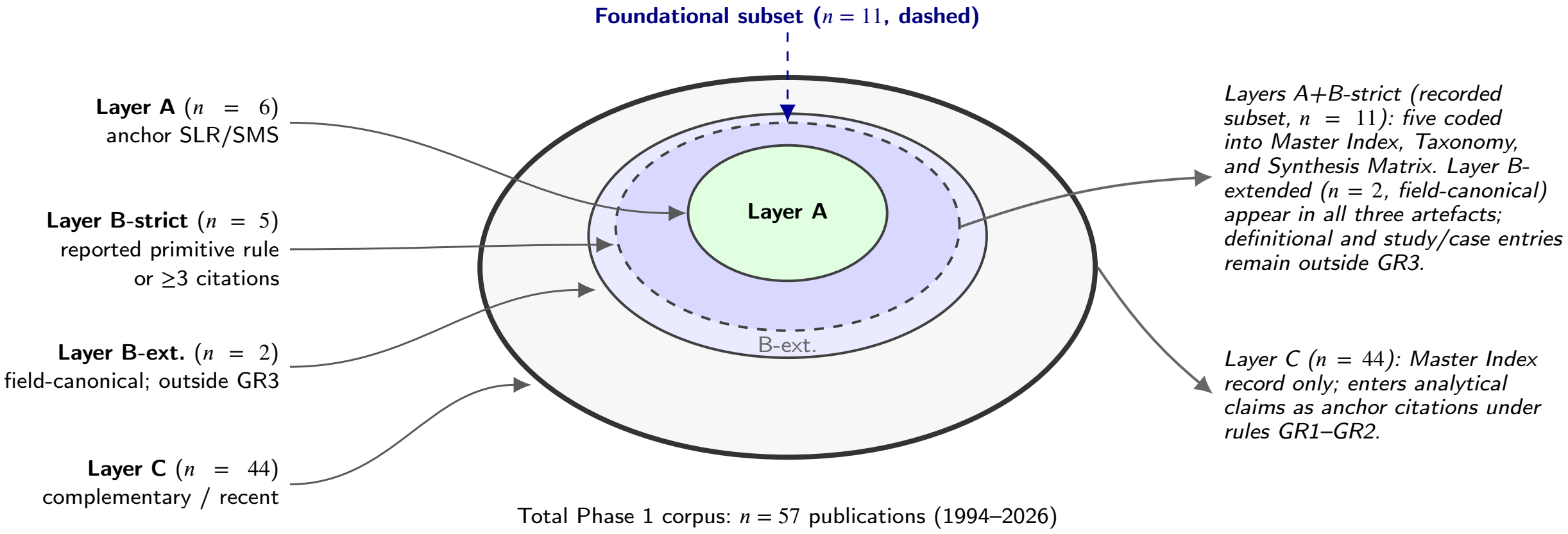
\begin{figure}[t]
\centering
\resizebox{\columnwidth}{!}{%
\begin{tikzpicture}[
    every node/.style={font=\footnotesize},
    layerC/.style={draw=black!80, ultra thick, fill=gray!6, ellipse, 
                   minimum width=68mm, minimum height=42mm},
    layerB/.style={draw=black!75, thick, fill=blue!8, ellipse, 
                   minimum width=44mm, minimum height=27mm},
    layerBin/.style={draw=black!75, thick, dashed, fill=blue!15, ellipse, 
                    minimum width=38mm, minimum height=23mm},
    layerA/.style={draw=black!75, thick, fill=green!12, ellipse, 
                   minimum width=22mm, minimum height=15mm},
    leftcallout/.style={font=\scriptsize, anchor=east, align=right, 
                        text width=32mm},
    feedlabel/.style={font=\linespread{0.95}\selectfont\scriptsize\itshape, align=left, text width=38mm},
    arrow/.style={-{Latex[length=2mm,width=2mm]}, thick, draw=black!60},
    leader/.style={-{Latex[length=2mm,width=1.8mm]}, semithick, draw=black!65}
]

\node[layerC] (lc) at (0,0) {};

\node[layerB] (lb) at (0,0.35) {};

\node[layerBin] (lbin) at (0,0.45) {};

\node[layerA] (la) at (0,0.6) {};

\node[font=\scriptsize\bfseries, anchor=center] at (la.center) {Layer~A};

\node[font=\scriptsize\bfseries, text=blue!50!black, anchor=south, 
      inner xsep=2pt, inner ysep=1pt] 
      at (0, 2.6) 
      {Foundational subset ($n=11$, dashed)};
\draw[leader, dashed, blue!60!black] (0, 2.6) -- (0, 1.6);

\node[font=\scriptsize, text=black!60, anchor=center] 
      at (0,-0.85) {B-ext.};

\node[leftcallout] (cA)  at (-5.5, 1.6)  
    {\textbf{Layer~A} ($n=6$)\\[1pt]anchor SLR/SMS};
\node[leftcallout] (cB)  at (-5.5,0.2)  
    {\textbf{Layer~B-strict} ($n=5$)\\[1pt]\green{reported primitive rule}\\[1pt]
     \green{or $\geq$3 citations}};
\node[leftcallout] (cBe) at (-5.5,-1.1)  
    {\textbf{Layer~B-ext.} ($n=2$)\\[1pt]\green{field-canonical; outside GR3}};
\node[leftcallout] (cC)  at (-5.5,-2.4)  
    {\textbf{Layer~C} ($n=44$)\\[1pt]complementary / recent};

\draw[leader] (cA.east)  to[out=0, in=180] (la.west);
\draw[leader] (cB.east)  to[out=0, in=180] ([xshift=0mm, yshift=-2mm]lbin.west);
\draw[leader] (cBe.east) to[out=0, in=180] ([xshift=1mm, yshift=-6mm]lb.west);
\draw[leader] (cC.east)  to[out=0, in=180] ([xshift=6mm, yshift=-13mm]lc.west);

\node[feedlabel, anchor=west] (a1) at (4.7, 1.0)  
    {Layers~A+B-strict (\green{recorded subset, $n=11$): five coded into} 
     Master~Index, Taxonomy, and Synthesis~Matrix. Layer~B-extended 
     \green{($n=2$, field-canonical) appear in all three artefacts; definitional and study/case entries remain outside GR3.}};
\node[feedlabel, anchor=west] (a2) at (4.7,-1.4) 
    {Layer~C ($n=44$): Master~Index record only; enters analytical claims 
     as anchor citations under rules GR1--GR2.};

\draw[arrow] (lbin.east) to[bend left=8] (a1.west);
\draw[arrow] (lc.east) to[bend right=8] (a2.west);

\node[font=\scriptsize, anchor=north] 
      at ([yshift=-4mm]lc.south) 
      {Total Phase~1 corpus: $n=57$ publications (1994--2026)};

\end{tikzpicture}%
}
\caption{Concentric structure of the Phase~1 literature corpus ($n=57$).
Shows the relationship between anchor secondary studies (Layer~A, $n=6$),
foundational primary studies (Layer~B, $n=7$, partitioned into 
B-strict inside the dashed boundary and B-extended outside it), and 
complementary/recent works (Layer~C, $n=44$). The dashed boundary delineates 
the \emph{foundational subset} (Layer~A $\cup$ Layer~B-strict, $n=11$).}
\label{fig:corpus-layers}
\end{figure}

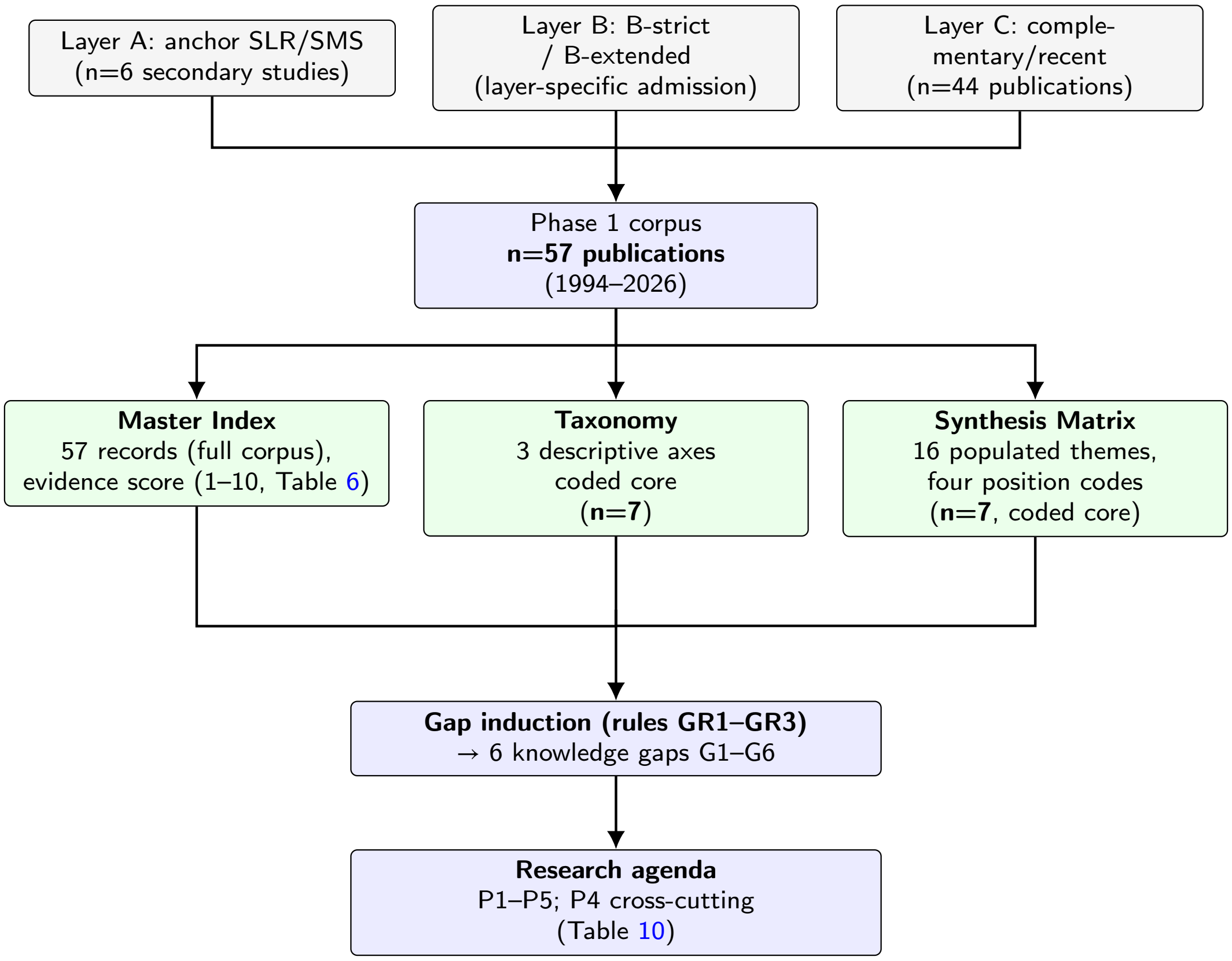
\begin{figure*}[t]
\centering
\resizebox{0.85\textwidth}{!}{%
\begin{tikzpicture}[
    node distance=4mm and 4mm,
    every node/.style={font=\footnotesize},
    layer/.style={draw, rounded corners=2pt, minimum height=8mm, text width=38mm, align=center, fill=gray!8},
    output/.style={draw, rounded corners=2pt, minimum height=8mm, text width=42mm, align=center, fill=blue!8},
    artefact/.style={draw, rounded corners=2pt, minimum height=8mm, text width=40mm, align=center, fill=green!8},
    arrow/.style={-{Latex[length=2mm,width=2mm]}, thick}
]
\node[layer] (la) {Layer~A: anchor SLR/SMS\\(n=6 secondary studies)};
\node[layer, right=of la] (lb) {\green{Layer~B: B-strict / B-extended}\\\green{(layer-specific admission)}};
\node[layer, right=of lb] (lc) {Layer~C: complementary/recent\\\green{(n=44 publications)}};
\node[output, below=10mm of lb] (corpus) {Phase~1 corpus\\\textbf{n=57 publications}\\(1994--2026)};
\node[artefact, below=10mm of corpus, xshift=-46mm] (mi) {\textbf{Master Index}\\57~records (full corpus),\\ evidence score (1--10, Table~\ref{tab:evidence-dist})};
\node[artefact, below=10mm of corpus] (tx) {\textbf{Taxonomy}\\3 descriptive axes\\coded core\\(\textbf{n=7})};
\node[artefact, below=10mm of corpus, xshift=46mm] (sm) {\textbf{Synthesis Matrix}\\16 populated themes,\\ four position codes\\(\textbf{n=7}, coded core)};
\node[output, below=18mm of tx, text width=56mm] (gaps) {\textbf{Gap induction (rules GR1--GR3)}\\$\rightarrow$ 6 knowledge gaps G1--G6};
\node[output, below=8mm of gaps, text width=56mm] (prio) {\textbf{Research agenda}\\P1--P5; \green{P4 cross-cutting}\\(Table~\ref{tab:agenda})};
\draw[arrow] (la.south) -- ++(0,-5.6mm) -| (corpus.north);
\draw[arrow] (lb) -- (corpus);
\draw[arrow] (lc.south) -- ++(0,-4mm) -| (corpus.north);
\draw[arrow] (corpus.south) -- ++(0,-4mm) -| (mi.north);
\draw[arrow] (corpus) -- (tx);
\draw[arrow] (corpus.south) -- ++(0,-4mm) -| (sm.north);

\coordinate (join) at ([yshift=-8mm]tx.south);
\draw[thick] (mi.south) -- ++(0,-13.1mm) -| (join);
\draw[thick] (tx.south) -- (join);
\draw[thick] (sm.south) -- ++(0,-9.73mm) -| (join);
\draw[arrow] (join) -- (gaps.north);

\draw[arrow] (gaps) -- (prio);
\end{tikzpicture}%
}
\caption{Phase~1 protocol pipeline. Schematic of the systematic workflow processing the 57-publication corpus into three review artefacts (Master Index, Taxonomy, and Synthesis Matrix) to induce the six canonical knowledge gaps (G1--G6). \green{The gaps inform priorities P1, P2, P3 and P5; the cross-cutting research-practice challenge supplies P4 (Section~\ref{sec:challenges}).}}
\label{fig:phase1-pipeline}
\end{figure*}

Figure~\ref{fig:corpus-layers} depicts the resulting concentric corpus structure, and Figure~\ref{fig:phase1-pipeline} shows the pipeline through which the corpus was processed into the three analysis artefacts (Section~\ref{subsubsec:p1-artefacts-overview}).

\subsection{Phase 1 Taxonomy Axes and Bin Populations}
\label{appsub:taxonomy-bins}

\green{\hypersetup{linkcolor=revgreen,citecolor=revgreen}This appendix reports the recorded bin populations for the three taxonomy axes, based on the seven-publication coded core (Section~\ref{subsubsec:p1-corpus}). The axes are descriptive rather than orthogonal. Publications may occupy multiple bins and may be untagged on an axis, so the totals below count bin assignments rather than distinct publications: architectural paradigm $n=6$, application domain $n=5$, and research methodology $n=9$. These totals should not be compared as coverage denominators with the eleven-publication foundational subset.}

\begin{itemize}\emergencystretch 5em
    \item \textbf{Architectural paradigm (2 populated bins, n=6):} general/domain-agnostic ($n=5$), IoT/Edge/Fog ($n=1$). Seven further candidate bins (Lambda, Kappa, Spark-based, Flink-based, cloud-native/microservices, MLOps/ML pipelines, layered/component-based) were registered during axis design to anticipate Big~Data and ML architectures, \green{\hypersetup{linkcolor=revgreen,citecolor=revgreen}but have no recorded assignments in the coded core. They remain nominal placeholders, not evidence that the foundational literature or wider field lacks those paradigms.} \green{Examples discussed outside the coded core include the MLOps architecture of \citet{kumara2022requirements}, recorded in Layer~C, and the Big~Data architecture of \citet{paakkonen2015reference}, cited as supplementary literature outside the 57-publication inventory. Neither contributes an assignment to the coded taxonomy.}
    \item \textbf{Application domain (4 populated bins, n=5):} general SE ($n=2$), Industry~4.0/manufacturing, healthcare/AAL, defence/C2 ($n=1$ each). Five further bins (e-contracting/business, education, critical systems, software testing, sustainability) were registered during axis design \green{\hypersetup{linkcolor=revgreen,citecolor=revgreen}but have no recorded assignments in the seven-publication coded core.}
    \item \textbf{Research methodology (4 populated bins, n=9):} SLR/SMS ($n=3$), case study ($n=3$), conceptual/framework proposal ($n=2$), foundational/seminal method definition ($n=1$). Three further bins (survey/interview, empirical experiment, experience report) were registered during axis design \green{\hypersetup{linkcolor=revgreen,citecolor=revgreen}but have no recorded assignments in the seven-publication coded core.}
\end{itemize}

\green{\hypersetup{linkcolor=revgreen,citecolor=revgreen}Across the 18 bins counted here (excluding the seven unpopulated paradigm placeholders), 5 contain one publication, 8 are empty, and 5 contain two or more. These figures describe the recorded assignments of the seven coded publications.}

\green{These descriptive counts cover the seven-publication coded core; GR3 uses its five foundational publications. The underlying assignments are available in the research vault (Section~\ref{subsubsec:p1-coding}).}

\subsection{Phase 1 Synthesis Matrix Theme Index}
\label{appsub:themes}

During Phase~1, a hybrid deductive/inductive thematic synthesis process yielded 23 candidate themes. \green{Cells were coded for the seven-publication coded core (P2, P3, P8, P10, P13, P14, P18): five members of the 11-publication foundational subset plus the two field-canonical Layer~B-extended sources, whose retained definitional and study/case entries do not enter GR3. The remaining six recorded foundational publications carry no cells (Section~\ref{subsubsec:p1-corpus}).} Of these, 16 themes were populated with concrete findings \green{from the coded core}, while 7 themes remained empty. These empty themes are preserved to maintain the structural audit trail, as their primary evidence resides within Layer~C primary studies that were not coded to depth under the staged-coding layer rule.

Table~\ref{tab:synthesis-themes} presents the complete index of all 23 candidate themes, providing the ID, theme name, conceptual scope, populated status, \green{\hypersetup{linkcolor=revgreen,citecolor=revgreen}and the corresponding coded-core publication IDs.}

\begingroup
\footnotesize
\setlength{\tabcolsep}{4pt}
\renewcommand{\arraystretch}{1.1}
\begin{longtable}{@{}c p{0.20\textwidth} p{0.45\textwidth} c p{0.18\textwidth}@{}}
\caption{The Phase 1 thematic synthesis index (23 candidate themes).}
\label{tab:synthesis-themes} \\
\toprule
\textbf{ID} & \textbf{Theme Name} & \textbf{Conceptual Scope / Focus} & \textbf{Status} & \textbf{\green{\hypersetup{linkcolor=revgreen,citecolor=revgreen}Coded-core Papers}} \\
\midrule
\endfirsthead

\multicolumn{5}{@{}l}{\textit{(Table~\ref{tab:synthesis-themes} continued from previous page)}} \\
\toprule
\textbf{ID} & \textbf{Theme Name} & \textbf{Conceptual Scope / Focus} & \textbf{Status} & \textbf{\green{\hypersetup{linkcolor=revgreen,citecolor=revgreen}Coded-core Papers}} \\
\midrule
\endhead

\midrule
\multicolumn{5}{r@{}}{\textit{(continued on next page)}} \\
\endfoot

\bottomrule
\endlastfoot

1 & Latency vs. Throughput Trade-offs & Fundamental design tensions between low-latency stream processing and high-throughput batch execution. & Empty & --- \\
2 & Standardisation vs. Flexibility & The structural balance between prescribing architectural standardization and facilitating context-specific design flexibility. & Populated & P2, P3, P10 \\
3 & Evaluation Methods for RAs & Methodologies for evaluating or validating RAs, including scenario-based techniques or multi-framework comparative assessments. & Populated & P2, P3, P8, P10, P13, P14 \\
4 & RA Design Process \& Methodology & Systematic workflows, processes, and methods for designing, representing, and establishing RAs. & Populated & P3, P10, P14 \\
5 & Industry Adoption \& Perception & The empirical adoption rate and practical perception of RAs, particularly the gap between research-originated RAs and industrial expectations. & Populated & P3, P8 \\
6 & Quality Attributes in RAs & Characterisation and trade-off analysis of architectural quality attributes within RAs. & Populated & P8, P13, P14 \\
7 & Technical Debt \& Sustainability & The relationship between reference architectural patterns and long-term technical debt management or systemic sustainability. & Empty & --- \\
8 & Agile \& RA Compatibility & Compatibility and integration models between rigid RAs and iterative agile software development processes. & Empty & --- \\
9 & Domain-Specific vs. Domain-Agnostic & Trade-offs and design criteria governing reference models targeting specific application verticals vs. general domain-agnostic foundations. & Populated & P2, P3 \\
10 & Product Line \& Evolution Support & Core mechanisms through which RAs guide software product lines and accommodate systematic system evolution. & Populated & P3 \\
11 & Stakeholder Management & Classification and active engagement models for distinct sponsor, designer, and user stakeholder groups of RAs. & Populated & P2, P14 \\
12 & AI/ML Integration in Architecture & Architecture considerations and patterns for integrating machine learning pipelines, LLMs, and MLOps platforms. & Empty & --- \\
13 & Big Data RAs & Pattern layers, technology stacks, and data pipeline components specific to big data management systems. & Empty & --- \\
14 & Architecture Decision-Making & Structured approaches for making, verifying, and traceably documenting architectural design decisions and rationales. & Populated & P10, P14 \\
15 & RA Success \& Failure Factors & Predictors, empirical conditions, and alignment factors determining RA success or failure. & Populated & P2, P3, P8, P13 \\
16 & Terminology \& Definition Confusion & Disambiguation challenges and the lack of standard terminology distinguishing RAs from concrete or product-line architectures. & Populated & P3, P10 \\
17 & RA Description \& Documentation & Quality, maturity, and systematic documentation standards of published RAs. & Populated & P8, P10 \\
18 & Knowledge Capture \& Reuse & Capturing architectural knowledge and design experience in reusable patterns and reference templates. & Empty & --- \\
19 & Tactics-Patterns Relationship & The mapping and analysis of the relationship between high-level architectural styles/patterns and concrete design tactics. & Populated & P14 \\
20 & RA Engineering Process & Formal processes for engineering RAs using model-driven or viewpoint-centric workflows. & Populated & P18 \\
21 & Meta-Decision-Making & Decision-making processes that govern the selection and prioritization of quality attribute goals and trade-offs. & Populated & P14 \\
22 & RA Sustainability \& Evolution & The capacity of reference models to adapt to changing organisational demands and shifting domain substrates over time. & Populated & P3 \\
23 & Agile SA Education & Methods, challenges, and curricula for training software architects in RA paradigms within agile contexts. & Empty & --- \\
\end{longtable}
\endgroup

The 16 populated themes contain \green{36} filled cells across the \green{seven} publications of the coded core: a mean of \green{2.25} cells per populated theme and \green{5.14} themes per publication, for a populated-cell density of \green{32.1\% (36} of $16\times 7=112$ possible cells).

\green{\hypersetup{linkcolor=revgreen,citecolor=revgreen}Those cells carry 37 evidence statements; Theme~10 contains two statements from one publication. Their position-code distribution is 31 \emph{Supports} (83.8\%) and 6 \emph{Foundational} (16.2\%); none is coded \emph{Nuances} or \emph{Contradicts}.}

\green{\hypersetup{linkcolor=revgreen,citecolor=revgreen}Nuance and conflicting evidence also appear in the wider literature, including industrial experience and architecture evaluations~\citep{graaf2014reference,trienekens2011quality,sobhy2021uncertainty}. These sources contribute narrative context rather than matrix cells; the citation list here is not a Layer~C membership list. Neither the matrix's uniform position codes nor its empty themes establish field maturity or consensus. We retain all four position codes so that the absence of recorded disagreement remains visible.}

\subsection{Phase 2 Qualitative Thematic Codebook}
\label{appsub:codebook}

Phase~2 semi-structured interview transcripts were analysed using thematic analysis. The deductive layer of the codebook was seeded from the Phase~1 gaps and priorities (Table~\ref{tab:gap-priority-trace}), while the inductive layer was generated constantly-comparatively. Table~\ref{tab:codebook} \green{lists the 14 gap-, priority- and theme-level codes that carry the deductive and inductive layers, with origin, operational definition, and a representative paraphrase for each. It is the parent-level codebook. The replication package supplies supporting sub-code definitions with selected source excerpts and the manuscript-reported new-code trajectory of Figure~\ref{fig:saturation}}.

\begin{table*}[p]
\centering
\caption{Thematic analysis codebook (deductive and inductive codes).}
\label{tab:codebook}
\footnotesize
\setlength{\tabcolsep}{4pt}
\renewcommand{\arraystretch}{0.92}
\begin{tabular}{@{}p{0.21\textwidth}p{0.09\textwidth}p{0.26\textwidth}p{0.36\textwidth}@{}}
\toprule
\textbf{Code} & \textbf{Origin} & \textbf{Operational Definition} & \textbf{\green{Representative Paraphrase}} \\
\midrule
\multicolumn{4}{l}{\textbf{Deductive Codebook Layer (Gaps and Priorities)}} \\
\midrule
\texttt{KG-KNOWLEDGE} & Deductive & Lack of outcome measurement for knowledge transfer (Gap~G1). & \emph{``The engineers know it is better, but physically proving it is hard.'' [I8]} \\
\texttt{KG-SHORTFALL} & Deductive & The seek-vs-achieved benefit shortfall gap (Gap~G2). & \emph{``There is a system mismatch between sought and achieved benefits.'' [I2]} \\
\texttt{KG-CAUSALITY} & Deductive & Causal chain from RA adoption to quality (Gap~G3). & \emph{``Measuring quality outcomes of RA design choices is our hardest problem.'' [I7]} \\
\texttt{KG-STANDARD} & Deductive & Conditions for standardisation-vs-facilitation (Gap~G4). & \emph{``\green{We know the conditions under which standardisation RAs succeed or fail.}'' [I8]} \\
\texttt{KG-CONGRUENCE} & Deductive & Validation of Angelov et al.'s congruence framework (Gap~G5). & \emph{``Complexity grows when RAs span multiple enterprise boundaries.'' [I6]} \\
\texttt{KG-EVOLUTION} & Deductive & Longitudinal impact of domain evolution rates (Gap~G6). & \emph{``\green{Growth can expose scaling limits in existing architectures.}'' [I7]} \\
\texttt{PR-BENEFIT-MEAS} & Deductive & Priority P3 (measuring ROI and quality outcomes of RAs). & \emph{``We desperately need studies quantifying actual design acceleration.'' [I7]} \\
\texttt{PR-LONG-ADOPT} & Deductive & Priority P1 (longitudinal studies of RA adoption). & \emph{``We need to track how reference models decay over 5--10 years.'' [I3]} \\
\midrule
\multicolumn{4}{l}{\textbf{Inductive Codebook Layer (Emergent Themes)}} \\
\midrule
\texttt{IC-MEASUREMENT-VOID} & Inductive & Belief in RA value with absolute absence of tracking tools. & \emph{``We know that it's safer and quicker, but we don't track it.'' [I8]} \\
\texttt{IC-DESIRE-PATH} & Inductive & Successful adoption requires aligning RAs with least-resistance paths. & \emph{``If the architecture causes friction, engineers will bypass it.'' [I8]} \\
\texttt{IC-SUBSET-USE} & Inductive & Adopting only a subset of the RA rather than the whole. & \emph{``\green{Some users may benefit from understanding and applying a subset.}'' [I6]} \\
\texttt{IC-DOMAIN-AS-FRAME} & Inductive & Domain context acting as primary moderator for effectiveness. & \emph{``\green{Customer uptake and growth rates are difficult to predict.}'' [I7]} \\
\texttt{IC-ORG-CHANGE} & Inductive & Blocking factors are political or organisational, not technical. & \emph{``The real blockers for RAs are organisational alignment.'' [I5]} \\
\texttt{IC-AI-TOOLING} & Inductive & Generative/agentic AI as new consumer and destabiliser of RAs \green{(across interview sections; partly prompted).} & \emph{``I think you're missing the whole AI thing.'' [I8]} \\
\bottomrule
\end{tabular}
\end{table*}

\begin{table*}[p]
\centering
\caption{\green{Worked trace from recorded literature coding to practitioner assessment.}}
\label{tab:worked-example}
\footnotesize
\setlength{\tabcolsep}{6pt}
\begin{tabular}{|p{0.96\textwidth}|}
\hline
\smallskip
\leavevmode\green{\hypersetup{linkcolor=revgreen,citecolor=revgreen}This example follows corpus publication P3, \citet{angelov2012framework}, into the synthesis underlying G5 and its associated research priority P2. It distinguishes the recorded coding from the subsequent assessment of the research agenda.}
\begin{enumerate}
    \item \textbf{\green{Corpus record:}} \green{The Master Index identifies publication P3 as a Layer~B-strict publication and assigns it an evidence score of 7.}
    \item \textbf{\green{Taxonomy:}} \green{Publication P3 appears under general/domain-agnostic reference architectures and general software engineering. Its methodology entries are case study and conceptual/framework proposal.}
    \item \textbf{\green{Theme coding:}} \green{The synthesis matrix records publication P3 under Theme~9 (Domain-Specific vs.\ Domain-Agnostic RAs) and Theme~15 (RA Success Factors \& Failure Modes). These entries concern architectural scope and context--goal--design congruence.}
    \item \textbf{\green{Gap and priority:}} \green{\hypersetup{linkcolor=revgreen,citecolor=revgreen}Table~\ref{tab:gap-priority-trace} links these themes to G5 and maps G5 to research priority P2.}
    \item \textbf{\green{Practitioner assessment:}} \green{\hypersetup{linkcolor=revgreen,citecolor=revgreen}The original G5 significance-rating probe and the forced-ranking task for research priority P2 assess the agenda. Six of nine participants rated G5 at least 4; research priority P2 received a mean rank of 4.00 and no first-place votes (Tables~\ref{tab:gap-likert} and~\ref{tab:rank}).}
    \item \textbf{\green{Integration:}} \green{\hypersetup{linkcolor=revgreen,citecolor=revgreen}The joint display distinguishes the perceived significance of G5 from the lower relative priority assigned to research priority P2 (Table~\ref{tab:joint-display}). These judgements assess the research agenda, not the validity of publication P3 or its congruence framework.}
\end{enumerate} \\
\hline
\end{tabular}
\end{table*}

\subsection[Worked Trace from Literature Coding to Practitioner Assessment]{\green{Worked Trace from Literature Coding to Practitioner Assessment}}
\label{appsub:worked-example}

\green{\hypersetup{linkcolor=revgreen,citecolor=revgreen}Table~\ref{tab:worked-example} follows publication P3 through its recorded coding, its contribution to gap synthesis, and the practitioner assessment of the resulting agenda.}

\clearpage
\bibliographystyle{elsarticle-harv}
\bibliography{references}

\end{document}